# Predicting Correlated Disordered Nanowire Networks from Local to Global Heterogeneity

Linlin Sun[1,2,3], Xiongye Xiao[4], Alain Kardar[1,2,3], Wenbing Wu[1,2,3,5], Sangwok Bae[1,2,3,6], Paul Bogdan[2,7], Xiaoming Mao[2,8], Nicholas A. Kotov[1,2,3,6]*

*Corresponding author: kotov@umich.edu

[1] Department of Chemical Engineering, University of Michigan, Ann Arbor, MI, 48109, USA;

[2] NSF Science and Technology Center for Complex Particles and Particle Systems (COMPASS), University of Michigan, Ann Arbor, MI, 48109, USA;

[3]Biointerfaces Institute, University of Michigan, Ann Arbor, MI, 48105, USA.

[4]Ming Hsieh Department of Electrical and Computer Engineering, University of Tennessee, Knoxville, TN, 37996, USA

[5]Michigan Center for Materials Characterization, University of Michigan, Ann Arbor, MI, 48109, USA.

[6] Department of Materials Science and Engineering, University of Michigan, Ann Arbor, MI, 48198, USA.

[7]Viterbi School of Engineering, University of Southern California, Los Angeles, CA, 90089, USA.

[8]Department of Physics, University of Michigan, Ann Arbor, MI, 48109, USA.

**ABSTRACT:** Complex materials with correlated disorder lack the spatial periodicity needed to predict their macroscopic organization by infinite space-filling operation common for crystalline structures. Here, we introduce a graph-theoretical framework enabling local-to-global structural prediction in such materials filling arbitrary large space. Using silver nanowire networks as a model system, we identify scale-dependent topological relationships and spatial correlations that govern their organization across multiple length scales. Incorporating these relationships into a graph growth model enables accurate reconstruction of large-area networks from limited electron microscopy data, outperforming conventional random-network models and image-based machine learning approaches. Importantly, the model predicts the size distribution and occurrence of rare mesoscale defects that cannot be identified from local observations. This approach establishes a mathematical foundation for predicting complex material architectures with correlated disorder.

## Introduction

If a repetitive segment of crystalline, liquid-crystalline or quasicrystalline material is given, one can extrapolate how it fills the macroscale space[1,2]. Similar extrapolation can also be done for amorphous materials and glasses due to consistent radial distribution function.[3–5] This is no longer possible for the complex materials that have partially ordered structure, because some assumptions that we typically take for granted, such as the independence of local unit cell characteristics on the global size of a crystal, may no longer be true[6–10]. Since the causes of the partial disorganization and correlated disorder are multiple, e.g. frustrated crystallization, imperfect self-assembly, kinetically arrested network formation, or high degree of component heterogeneity, they can also vary with the size of the system, thereby contributing to scale dependence of the structure.[6,11–14]

The lack of a space-filling framework for partially ordered complex materials hinders the systematic connections between structure and macroscale functionality **(Fig. S1a),** which can be difficult to overcome even with the help of machine learning (ML) because structurally distinct complex materials may appear similar, though their actual organization differs strongly.[6–10,15–20] While being fundamental in nature,[5,6,21,10,11,7] this problem has broad significance because materials partial order and correlated disorder are common in biology and technology[22–27], encompassing numerous fibrous networks, porous media, and membranes[28–33], thereby limiting our ability to understand, replicate and design their properties.[13,34–38]

Current methods rely on averaged statistical descriptors, such as average density, coordination number or pair correlation functions, together with qualitative inspection of micrographs.[5,25,26] These descriptors capture global tendencies but do not encode higher-order correlations, spatial heterogeneity or the hierarchical organization that often governs material behavior.[5,17] ML methods offer new possibilities through image-based reconstruction and generative models[17–19,39–43], but they usually require large training sets and operate directly on pixels, which makes it difficult to enforce physical meaning, topological consistency or long-range structural continuity.[20,44] Such approaches can reproduce local textures but struggle to predict global connectivity or to extrapolate far beyond the observed region.[44]

Here, we address these challenges by introducing a graph-theoretic (GT) framework for describing the structure of partially disordered materials that can fill arbitrary large space faithfully reproducing structural motif although it lacks translational or rotational symmetry. By representing material morphologies as graphs where nodes encode structural elements and edges encode physical or spatial relationships (**Fig S1**), we capture both topological connectivity and geometric organization within a unified graph representation.[15,45–47] Parameters describing organization of the graphs (i.e., graph-theoretical descriptors) encode multi-scale correlations and quantify the combination of order and disorder beyond traditional statistical measures. Using films of silver nanowires (NWs), we develop a graph-based generative model that bridges local structural information and global organization via scaling laws that determine the change of structural parameters with the total area of NW films. Importantly, this approach preserves large-scale connectivity and can predict the occurrence of rare defects observed in the extrapolated macroscale versions of the NW films, based on the mathematically defined spatial correlations encoded in the graph. (**Fig. S1**)

## AgNW films as networks with correlated disorder

Silver nanowires (NWs) form multifunctional coatings where the individual nanoscale element is interconnected with multiple others forming a percolating network with variable density.[36–38,46] Such films provide a representative example of materials with correlated disorder, in which nanoscale wire contacts, mesoscale density fluctuations, and macroscopic optoelectronic performance are coupled across length scales.[35,36] While displaying large degree of stochasticity, these films are not fully random because of spatial positioning of the NWs due to their mutual repulsion/attraction forces as well as strict restriction to planar placement of the NWs during the deposition process.[46] Optical images of the film reveal micron- to submillimeter-scale variations in apparent coverage, including sparse regions and hole-like domains, whereas SEM images resolve the underlying nanowire network and show that these large-scale variations arise from local differences in wire density, junction density, and connectivity (**Fig. 1a**). To quantify this structure, we represent each segmented NWs network as a structural graph, where nodes correspond to wire junctions or endpoints and edges correspond to NW segments between neighboring graph nodes.[46,47] This graph representation converts the image into easily measurable GT descriptors, including edge length, node degree, edge orientation, and centrality metrics. Concurrently, the analysis of the microscale SEM images establishes the statistical variability of these key structural parameters (**Fig. S2, Table S1, Fig. S3**).

The power of these descriptors can be demonstrated by identifying the structural patterns that govern the organization of the films. We compared the GT descriptors of the AgNW films with an independent-fiber Mikado model[48–50] (Methods; Supplementary Section S3). In this model, curved wires with the manufacturer's length (30 µm) and an experimentally matched bending stiffness (worm-like chains[51] with a persistence length of 20 µm) are placed with uniformly random positions and orientations, and their number is set so that the wire length per area equals the experimental value. The Mikado model therefore retains the properties of individual wires and the total amount of wire, but none of the correlations between wires: wire positions and orientations are independent, so the model has no preferred orientations and no spatial clustering, and its node density, mean degree and edge-length distribution are outcomes rather than inputs (Fig. S5). Against this baseline, the experimental networks showed a non-uniform, edge-class-specific deviation pattern (**Fig. 1b; Figs. S4–S9**). At a cell size of 10 µm, node density and short-edge density varied in space about as much as expected for independent wires ($|Z| < 2$), whereas long-edge density and long-edge fraction were substantially more variable and spatially organized. The long-edge result held for all thresholds and cell sizes tested, whereas the results for nodes and short edges depended on cell size (**Fig. S9**). The Mikado networks contain more long edges than the experiment, which contributes to their lower long-edge variation. The AgNW films therefore show mesoscale organization into long-edge-rich and long-edge-poor regions that independent wires do not reproduce.

Since these NWs can also display collective behavior over distances comparable with NW lengths, we also performed an analysis of the scaling behavior of the GT parameters. Specifically, graph descriptors were computed as a function of window size of nested SEM images (**Fig. 1c**). The number of nodes increased approximately linearly with sampled area, which is indicative of the constancy of the film density and is conceptually similar to constant density of crystalline and amorphous materials (**Fig. 1d**) with scale-invariable unit cell or pair-correlation function. However, the structural GT descriptors depended on window size to different degrees. Average closeness centrality decreased as a power law of the number of nodes (exponent $-0.36$ for $s \geq 1$, $R^2 = 0.98$; **Fig. S2b, table S1**), and average eigenvector centrality also decreased. Average degree increased in small windows and changed by only about 6% between $s = 1$ and $s = 100$ (**Fig. 1e, 1f**).

## Space-filling graphs

These scaling laws motivate a space-filling expansion of the locally observed structure. Unlike the tiling of a unit cell, this expansion must reproduce statistical relationships rather than a fixed motif. We therefore developed a spatial graph generator that expands a local SEM-derived AgNW graph into a larger network by combining local graph statistics, scaling laws and physical constraints (**Fig. S10**; Supplementary Note 1). The generator places nodes according to a spatially varying density and adds edges according to edge-length, angular and spatial terms. The spatial term uses a long-edge field that is generated once, before the edges are placed, and is anticorrelated with the node density (**Figs. S10, S11**). Two scaling relations, for the number of nodes and the mean degree, predict the values of the full field from those of the observed window. Their coefficients were calibrated on 70 fully imaged fields; when a network is generated, only the 32 × 32 µm window is observed. Outputs larger than the 320 × 320 µm calibration fields extrapolate beyond the calibrated range.

To test the generator, we used 70 SEM fields of view (320 × 320 µm each) to calibrate all models and kept 20 further fields for testing only. All 90 fields are from the same film, so the test measures prediction in unseen regions of that film. For each test image, the central 32 × 32 µm region was given to the generator as input, and the network was expanded to the full 320 × 320 µm field, a 100-fold increase in area (scale s = 100). The same input regions were given to six comparison models (materials and methods; Supplementary Note 3): an independent-fiber Mikado model[48], in which curved wires of the manufacturer's length are placed at random with the same wire length per area as in experiment; two random spatial graphs, the random geometric graph (RGG)[52] and the Waxman graph;[53] two image-generation methods, a denoising diffusion probabilistic model (DDPM) extended outward by RePaint inpainting[54] and image quilting;[55] and the generator with its spatial feedback removed (ablation). Each model produced one output per held-out input, giving 20 outputs per model. All outputs were rendered as binary images and converted to graphs with the same StructuralGT pipeline used for the experimental images.

The extrapolated graphs preserve the mixed short- and long-edge organization of experimental NW films (**Fig. 2, a to d; Fig. S12**). Their mean degree follows the experimental increase with network size but is about 6% higher (2.72, compared with 2.56 ± 0.09 in the held-out and 2.70 in the calibration images; **Fig. 2e**), and their distributions of node degree, edge length and junction angle are close to experiment (**Fig. 2, f to h**). They also preserve large-scale connectivity, as measured by the closeness centrality, which follows the experimental values from s = 1 to s = 100 (**Fig. S13d**). The Mikado model reproduces random-fiber deposition but overestimates the mean degree (3.27) and lacks the mesoscale spatial organization of the experiment: the variation of its long-edge field is about 35% lower than in experiment (**Fig. 2j**). DDPM matches the experimental mean degree (accuracy 99%) but produces about 40% more nodes, too few long edges (**Fig. S15**) and a different hole population. Across five descriptor groups — local structure, size scaling, spatial heterogeneity, the Fourier spectrum and voids (**table S2**) — the generator had the best mean rank (1.40, where 1 is best), followed by the ablated generator (2.80), DDPM (3.00), image quilting (3.80), Mikado (4.80), Waxman (5.20) and RGG (7.00) (**Figs. S13–S18**). The generator was best in voids and, by small margins, in size scaling (score 1.04 versus 1.08 for DDPM) and spatial heterogeneity (1.92 versus 2.00 for the ablated generator). Quilting was closest on local structure (1.23 versus 1.44 for the generator). Mikado matched the Fourier spectrum most closely (1.11 versus 1.17 for the generator), showing that image-level spectra alone cannot distinguish these networks. Accurate prediction of AgNW structure therefore requires more than matching local distributions or image texture; it requires the simultaneous preservation of connectivity, scale-dependent topology and mesoscale spatial heterogeneity.

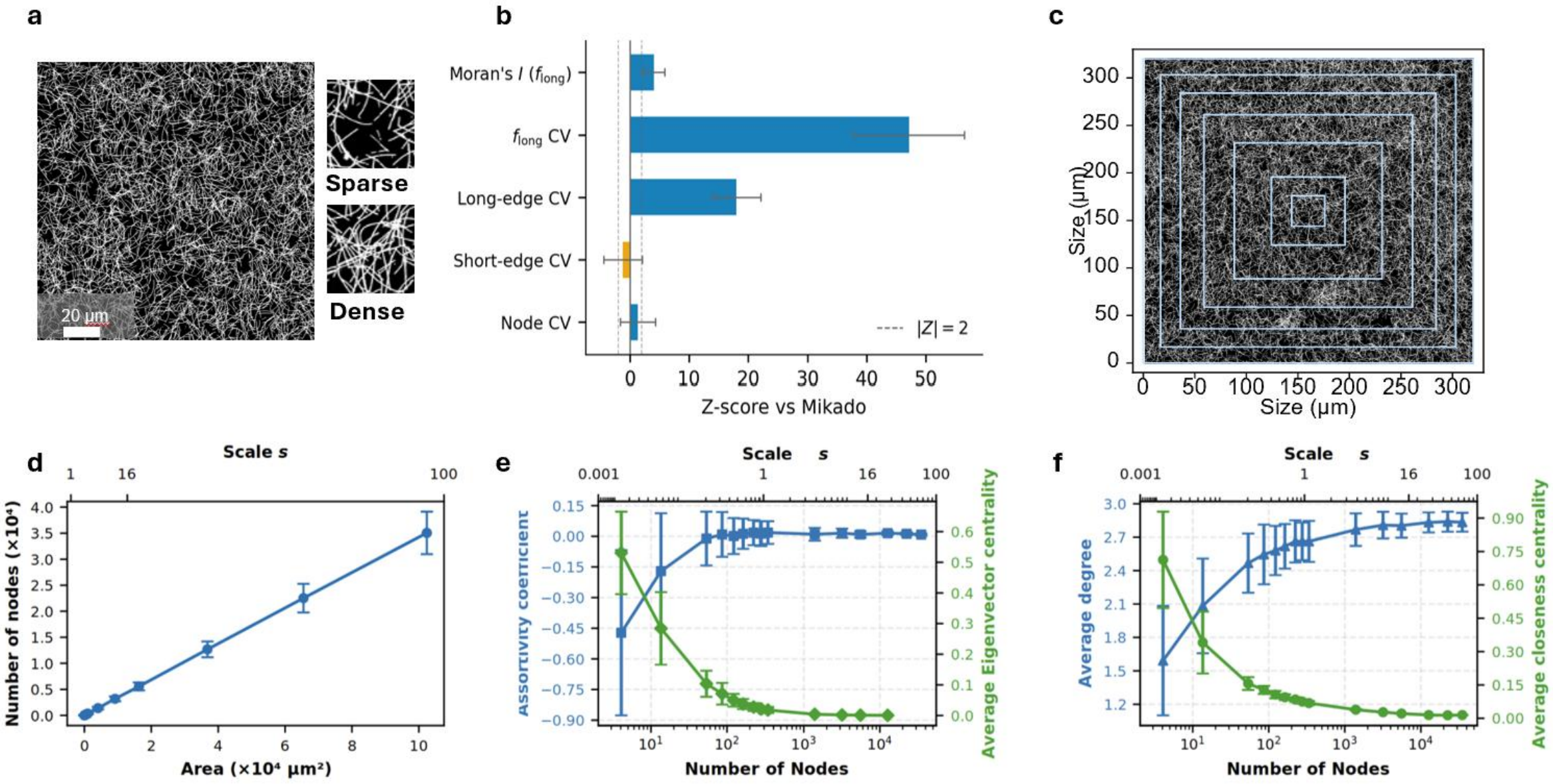

**Figure 1 | AgNW films are correlated-disordered graph networks with edge-class-specific spatial heterogeneity.**

(a) SEM image of a single-layer, layer-by-layer assembled AgNW film; insets, examples of sparse and dense regions.(b) Deviation of experimental AgNW networks from an independent-fiber Mikado model. Bars show mean Z-scores of five spatial metrics of 70 experimental graphs relative to 100 Mikado graphs (error bars, s.d. across experimental graphs). Vertical dashed lines mark $|Z| = 2$. Node-density and short-edge-density variations lie within $|Z| < 2$, whereas long-edge-density variation ($Z \approx +18$), long-edge-fraction variation ($Z \approx +47$) and the spatial autocorrelation of the long-edge fraction, Moran's I ($Z \approx +4$), lie far outside the Mikado distribution, indicating heterogeneity specific to long edges. (c) Nested-window sampling used for graph scaling analysis. Square windows of increasing size were extracted from SEM images to quantify how graph descriptors change with observation scale. (d) Number of graph nodes as a function of sampled area. The linear relation corresponds to a constant node density of about 0.34 $\mu m^{-2}$ and supports comparison of graph descriptors across window sizes. Top axis, scale s (sampled area divided by the 32 × 32 µm base window).(e) Scale dependence of average assortativity coefficient and average eigenvector centrality as functions of graph size. Assortativity rises from about −0.45 in the smallest windows to about 0 at $\sim 10^2$ nodes and stays constant thereafter. Eigenvector centrality decreases as the graph expands, reflecting the dilution of local high-centrality neighborhoods in larger connected networks. (f) Scale dependence of *average degree* and *average closeness centrality.* Average degree approaches a stable value at larger graph sizes, whereas closeness centrality continually decreases with network size, motivating the use of scaling laws rather than single-scale descriptors.

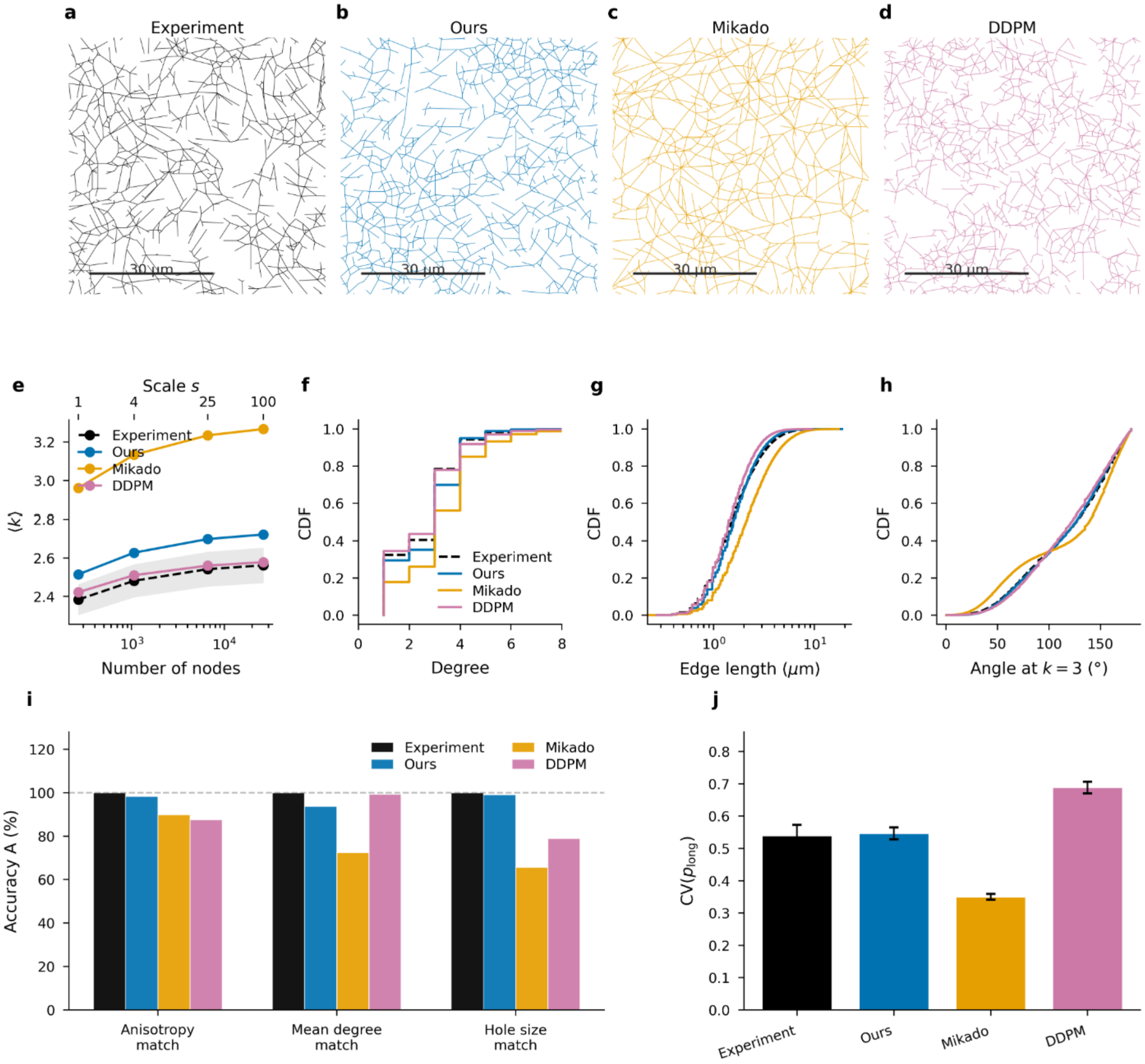

**Figure 2 | Graph generation preserves local structural motifs, scaling behavior and spatial heterogeneity.**

Unless noted, Experiment, Ours, Mikado and DDPM each use one 320 × 320 µm graph from every held-out field of view 71–90. Each generated graph was expanded from the central 32 × 32 µm region, rendered at 1.2 px line width and converted to a graph with the same StructuralGT pipeline as the experimental images. Experiment (Exp.) in all quantitative panels denotes the same 20 held-out fields of view. Ours, space-filling graph generator; Mikado, independent curved fibers (wire length 30 µm, persistence length 20 µm) at the experimental wire length per area; DDPM, denoising diffusion probabilistic model operating on images. (A to D) Representative graph crops (about 62 µm side) from held-out field of view 72 for experiment (A), Ours (B), Mikado (C) and DDPM (D). (E) Mean degree $\langle k \rangle$ versus number of nodes (bottom axis) and scale s (top axis), where s is the analyzed area divided by the 32 × 32 µm input area (s = 1, 4, 25 and 100 for windows of 32, 64, 160 and 320 µm side). Gray band, experimental mean ± 1 s.d. across images. (F to H) Cumulative distributions of node degree (F), edge length (G) and junction angle at degree-3 nodes (H), pooled over all images of each model. (I) Accuracy relative to experiment, $A = 100 \times (1 - |x - x_{Exp}|/|x_{Exp}|)$, set to 0 if negative, for the density of holes larger than 15 µm (after coverage matching; Fig. 3E), the mean degree and the median hole area (without coverage matching), computed on the 20 held-out fields of view. For the coverage-matched median hole diameter, Mikado scores 99% (fig. S19C). Spectral anisotropy is shown in fig. S17. (J) Coefficient of variation of the long-edge field, $CV(p_{long})$, within each image (mean ± s.d. across images). The Mikado bar in (J) uses five outputs for each of images 71–74.

## Defect statistics predicted by generated graph networks

The generated networks can also be used to study features that are too rare to be measured in a single input window. For engineering any material, an important question is the occurrence of rare defects that degrade performance. In NW films, these defects are holes in the network, ranging from about 2 µm to about 25 µm in equivalent diameter. Small holes are common, whereas large holes are rare in the small areas accessible to electron microscopy but are clearly visible in large-area optical images (**Fig. 3a**). Holes larger than 15 µm occur at about 97 per $mm^2$ in our film, that is, about one per ten 32 × 32 µm input windows, so their frequency cannot be measured from the input itself. Large holes are particularly detrimental to the electrical and optical uniformity of the film [34,36].

To test whether the generator predicts these defects (**Fig. 3, c and d**), we compared the 20 held-out experimental fields of view with the full generator, the ablated generator, Mikado and DDPM, all expanded from the same 32 µm inputs. No hole statistics are used as inputs to the generator. Because hole area depends directly on the fraction of the image covered by wires, the wire coverage of every model was matched to the experiment (27.2%) before hole detection (materials and methods). The full generator reproduced the density of holes larger than 15 µm: 89 holes per $mm^2$, compared with 97 per $mm^2$ in experiment, whereas Mikado gave 35 per $mm^2$, DDPM gave 11 per $mm^2$ and the ablated generator gave 4 per $mm^2$ (**Fig. 3e**). Removing the two spatial fields thus suppressed these holes about 23-fold. DDPM was sampled in 12.4 µm windows, smaller than these holes, which may contribute to its low count. The agreement does not extend to all sizes: the full generator produced about 81% more holes larger than 10 µm than the experiment and fewer very large ones (about 5 versus 23 per $mm^2$ above 20 µm). It also depends on the shape criterion, because at a solidity threshold of 0.5, which admits branched voids, the generator gave about half the experimental density above 15 µm (**Fig. S22**). The Wasserstein-1 distance, which is dominated by small holes, was similar for the generator (0.24 µm) and Mikado (0.23 µm).

The spatial arrangement of holes showed the same pattern. In non-overlapping windows of 40–64 µm, hole counts varied more than expected for randomly placed holes, by a factor of 1.6–1.9 in experiment and 1.9–2.3 for the full generator. Without the spatial fields this factor was 1.1–1.2, and Mikado and DDPM were close to the random expectation (**Fig. 3f**). The full generator also overestimates the clustering of holes by 17–24% for windows of 40–100 µm (and by 68% at L = 120 µm, where only four windows fit in each image), and gives a higher hole number density and hole area fraction (**Fig. S19**). Part of the area-fraction difference arises because the experimental images contain more irregular, branched voids, which are excluded by the hole shape criterion (**Fig. S20**).

These results show that matching average density or local graph descriptors is not sufficient to predict spatial heterogeneity. The generator reproduces the density of holes larger than 15 µm and the clustering of holes only when the spatial fields are included, which is consistent with the interpretation that mesoscale holes arise from correlated spatial organization of the network. The ablation removes both fields together and does not separate their contributions.

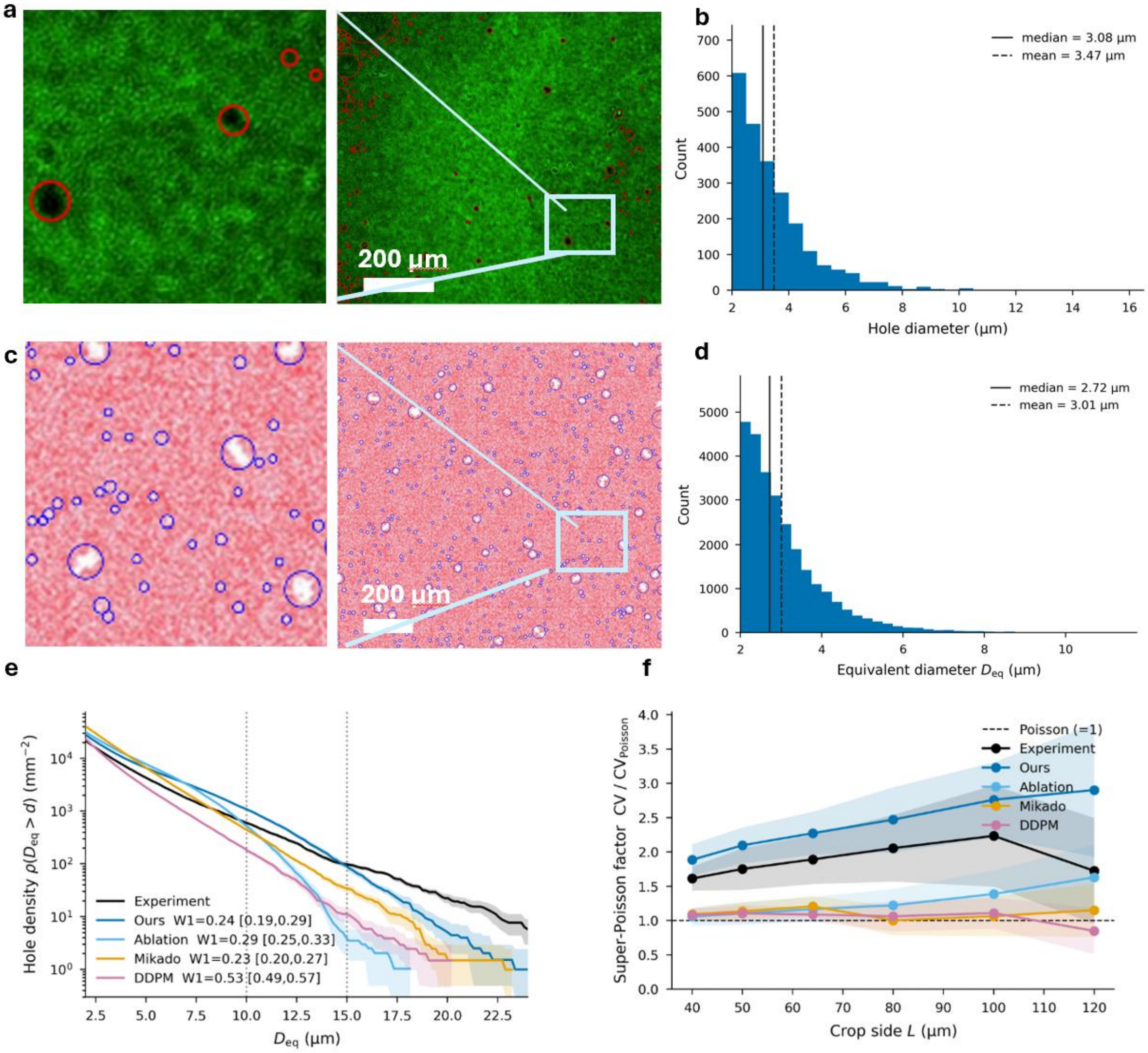

**Figure 3 | Spatial graph generation predicts mesoscale hole statistics in AgNW networks.**

(a) Example of a large-area optical image of an AgNW film (right) and an enlarged region (left). Red circles mark detected holes. Scale bar, 200 µm. (b) Distribution of hole equivalent diameter $D_{eq}$ (solid line, median 3.08 µm; dashed line, mean 3.47 µm). (c) Example of a generated AgNW network rendered as a coverage map (right) and an enlarged region (left), analyzed with the same hole-detection workflow as in (A). Blue circles mark detected holes. Scale bar, 200 µm. (d) Distribution of $D_{eq}$ in one generated network (solid line, median 2.72 µm; dashed line, mean 3.01 µm). (e) Number of holes larger than d per $mm^2$ of film, $\rho(D_{eq} > d)$, for the 20 held-out SEM fields of view (Exp.) and for models expanded from their central 32 µm regions (20 outputs per model; total area 2.05 $mm^2$ per series). Wire coverage of all models was matched to experiment (27.2%). Holes are closed background regions that do not touch the image border, with area ≥ 80 px ($D_{eq} \geq 1.96$ µm) and solidity ≥ 0.6. Shaded bands, 5–95% bootstrap intervals over images. The legend gives the Wasserstein-1 distance between each model's $D_{eq}$ distribution and experiment (bootstrap interval in brackets): Ours 0.24 µm, Ablation 0.29 µm, Mikado 0.23 µm and DDPM 0.53 µm. Dotted lines mark d = 10 and 15 µm. Curves end where fewer than two holes remain. (f) Super-Poisson factor of hole counts, $CV/CV_{Poisson}$, versus the side L of non-overlapping square windows; a value of 1 corresponds to randomly placed holes. Values are averaged over the 20 fields of view; bands, ± 1 s.d. At L = 120 µm only four windows fit in each image, so this point is noisy.

## Scalability limitations.

Agreement with experiment depended on both the input and the output size (**Fig. S21**). For outputs of 200–400 µm side, node-density accuracy A (materials and methods) was 80–98% for inputs of 25–100 µm, but for 800 µm outputs it fell to 70–82% for every input size. Accuracy was also lower for the smallest outputs (52–62% for 100 µm outputs from 25–50 µm inputs) and lowest (24%) when a 200 µm input was used to generate a 200 µm output, where the extracted node density was about 1.8 times the experimental value. As graph size increases, small local deviations may accumulate into long-range structural drift, and the k-d-tree-based growth becomes increasingly costly. The present implementation generated networks of up to about 4 million nodes. Larger devices will require hierarchical or multiscale generation strategies.

## Discussion

In this work, we introduced a descriptor-guided, space-filling graph generator that predicts the structure of large areas of AgNW networks from a partial observation, using scaling laws that connect local and global descriptors. The framework reproduced the main local statistics, the scaling of graph descriptors and part of the mesoscale spatial organization of experimental AgNW films over a 100-fold increase in area.

Our results demonstrate that correlated disorder is fundamentally distinct from purely random organization. Although these systems lack long-range periodicity, they nevertheless exhibit statistically stable structural correlations across multiple length scales. The convergence of graph descriptors beyond mesoscale observation windows suggests that partially disordered materials follow organizational rules that can be inferred from a limited region, despite the absence of crystallographic order.

Compared with purely image-based generative approaches, graph representations provide a physically interpretable description of partially disordered systems by explicitly encoding connectivity, geometry, and spatial organization. Image-generation baselines reproduced plausible local textures and, for image quilting, the best local structure, but they produced too few long edges and too few large holes (DDPM; **Fig. 3e, Fig. S15**) or exaggerated spatial clustering (image quilting; **Fig. S16**), and an independent-fiber model with the experimental wire length per area reproduced random-fiber deposition but not the mesoscale organization or the density of large holes.

Although we focused on silver nanowire networks as a representative two-dimensional system, the framework is not limited to this material class. It may generalize to other partially disordered systems, including particle assemblies, porous materials, biological fiber networks and three-dimensional aerogel structures.

Several limitations remain. First, all fields of view come from one film, so transfer to other films and preparation conditions remains to be tested. Second, the graph representation does not directly incorporate material physics such as electrical transport, mechanical response or assembly dynamics. Third, agreement with experiment decreases for the largest outputs (**Fig. S21**), and quantitative comparison of hole statistics is limited to 320 × 320 µm fields. The generator overestimates the clustering of holes, underestimates the number of holes larger than about 16 µm, and produces more compact holes than the experiment, which contains more branched voids (**Figs. S19, S20, S22**). It has less spectral power than the experiment at wavenumbers of about 0.04–0.07 $µm^{-1}$, and it does not model wire orientation, so the preferred orientations of the experimental films are not reproduced (**Fig. S17**). Fourth, the current implementation relies on handcrafted descriptors and heuristic growth rules. Differentiable optimization, physics-informed constraints or graph neural networks[45,46,56,57] may improve realism and scalability, and coupling to property prediction may enable inverse design.

## Conclusions

The outcomes of this work are threefold: (**1**) we introduce a GT framework for quantitatively describing and evaluating partially disordered material structures beyond conventional statistical measures; (**2**) we develop a graph model capable of reconstructing and predicting large-scale structures from limited local observations; and (**3**) we demonstrate that this approach outperforms an independent-fiber model, random spatial graphs and image-generation methods in preserving global connectivity, mesoscale spatial heterogeneity and the statistics of rare large holes.

## Data availability

Data, code, and materials availability: The code will be available at https://github.com/Linlin-resh/SLgenerator.git, and the SEM images and extracted graphs will be deposited in a public repository before publication.

## Acknowledgements

This research was supported in part through computational resources and services provided by Advanced Research Computing (ARC) at the University of Michigan, Ann Arbor. The authors acknowledge the financial support of the University of Michigan College of Engineering, the Biointerfaces Institute, and the Michigan Center for Materials Characterization (MC2) for the use of the instruments and staff assistance. The authors are grateful for the financial support from National Science Foundation (NSF) and specifically for grant #2243104, Center for Complex Particle Systems (COMPASS); grant #2317423 Lock-and-Key Interactions of Proteins and Chiral Nanoparticles, grant #2418861 CBET-EPSRC Chiroptical Second-Harmonic Scattering of Nanostructures and Their Biocomplexes. The authors also acknowledge an essential support from European Research Council via collaborative Synergy grant: 101166855 - GAP-101166855, CHIRAL-PRO: Handshake Complexes of Chiral Nanoparticles and Proteins. This material is based upon work supported by the NSF GRFP under Grant No. 1841052.

## Author contributions

N.A.K. guided the project. L.S. did all the calculations N.A.K., L.S wrote and edited the manuscript.

## Supplementary Materials

Materials and Methods. Supplementary Text (Supplementary Notes 1 to 5). Figs. S1 to S23. Tables S1 to S3. References (61–74).

*Supporting Information for*

# Predicting Correlated Disordered Nanowire Networks from Local to Global Heterogeneity

Linlin Sun[1,2,3], Xiongye Xiao[4], Alain Kardar[1,2,3], Wenbing Wu[1,2,3,5], Sangwok Bae[1,2,3,6], Paul Bogdan[2,7], Xiaoming Mao[2,8], Nicholas A. Kotov[1,2,3,6]*

*Corresponding author: kotov@umich.edu

[1] Department of Chemical Engineering, University of Michigan, Ann Arbor, MI, 48109, USA;

[2] NSF Science and Technology Center for Complex Particles and Particle Systems (COMPASS), University of Michigan, Ann Arbor, MI, 48109, USA;

[3]Biointerfaces Institute, University of Michigan, Ann Arbor, MI, 48105, USA.

[4]Ming Hsieh Department of Electrical and Computer Engineering, University of Tennessee, Knoxville, TN, 37996, USA

[5]Michigan Center for Materials Characterization, University of Michigan, Ann Arbor, MI, 48109, USA.

[6] Department of Materials Science and Engineering, University of Michigan, Ann Arbor, MI, 48198, USA.

[7]Viterbi School of Engineering, University of Southern California, Los Angeles, CA, 90089, USA.

[8]Department of Physics, University of Michigan, Ann Arbor, MI, 48109, USA.

**This file includes:**

Materials and Methods

Supplementary Text (Supplementary Notes 1 to 5)

Figs. S1 to S23

Tables S1 to S3

References (61 to 74)

# Materials and Methods

### ***Preparation of NW films***

AgNW films were fabricated by spray-assisted layer-by-layer deposition adapted from Wu et al.[1] A positively charged poly(ethyleneimine) (PEI) layer was first deposited on the substrate, followed by negatively charged AgNWs with a nominal length of 30 µm. Films were dried under ambient conditions before imaging.

### ***Scanning electron microscopy***

SEM images were acquired on a Thermo Fisher Scientific Helios 650 Nanolab SEM/FIB and an FEI Nova 200 Nanolab SEM/FIB at an accelerating voltage of 5.0 kV and a beam current of 0.40 nA, in secondary-electron mode with an Everhart–Thornley detector. All 90 fields of view used in this work were collected from one film, and imaging parameters were kept constant across all acquisitions.

### ***Optical microscopy***

Large-area images of the AgNW films were acquired by optical microscopy (**Fig. 3a**).

### ***Graph extraction***

Graph representations of nanowire networks were obtained using the StructuralGT software package[1,2]. SEM images were preprocessed to enhance contrast and suppress background noise, followed by skeletonization to extract nanowire centerlines.

Graph nodes were defined as junctions and endpoints, and edges corresponded to nanowire segments connecting these nodes. Spatial coordinates of nodes were retained for subsequent analysis.

### ***Structural descriptors***

Graph-based descriptors were computed to quantify network structure. These include node degree statistics, edge length distributions, angular distributions at junctions, and spatial heterogeneity measures. All descriptors were computed consistently across different observation sizes.

### ***Scaling analysis***

To quantify scale dependence, structural descriptors were evaluated in nested windows of increasing size within the SEM images (**Fig. 1c**). Global quantities, including the number of nodes, number of edges, and average degree, were analyzed as functions of observation size. Distributional descriptors were compared across scales to assess invariance of their shapes.

### ***Data split and evaluation protocol***

We used 90 SEM fields of view of 320 × 320 µm (1651 × 1651 px). Seventy (images 1–70) were used to calibrate the parameters of all models; the remaining 20 (images 71–90) were used only for testing. All fields are from the same film, so the test set measures prediction in unseen regions of that film and not transfer to other films. For each test image, the central 32 × 32 µm region served as the input, and every model generated the full 320 × 320 µm field from it once, giving 20 outputs per model. The scale s is defined as the output area divided by the 32 × 32 µm input area (s = 100 for a 320 × 320 µm output). All generated networks were rendered as binary images at 1.2 px line width, the central input region was replaced by the experimental pixels, and graphs were extracted with the same StructuralGT settings as the experimental images. Seed-to-seed variability of the generator was assessed separately with 48 random seeds (**Fig. S11f**). Uncertainties are 5–95% bootstrap intervals over images[3] unless stated otherwise.

### ***Graph generation***

A graph generative model was constructed to produce large-scale networks constrained by experimentally derived descriptors.

The generation process consists of three steps:

Node placement. Nodes are placed on a fine lattice (spacing 0.23 × 0.17 µm) without occupying adjacent sites. Their density varies in space and is described by Gaussian random fields for the logarithm of the density, conditioned on the density of the input window.

Edge formation. The edge set is initialized by Delaunay triangulation and updated by Markov-chain sweeps, in which candidate edges are identified with a k-d-tree–based neighbor search and scored by angular, edge-length and spatial terms. The spatial term uses a constant long-edge probability of 0.10 and a long-edge field that is generated once, before the edges are placed, with a correlation of −0.90 to the node density.

Size targets. The target number of nodes is predicted from the input window by a log–log regression fitted to the calibration images and multiplied by 1.50, which compensates for the lower number of nodes after the generated graph is rendered and extracted again. The target mean degree is predicted by a second regression, and the target number of edges follows from the two.

Generated networks were produced at multiple target sizes. See Supplementary Note 1.

### ***Evaluation metrics***

Generated networks were compared with the 20 held-out experimental fields of view using five descriptor groups: local structure, size scaling, spatial heterogeneity, the Fourier spectrum and voids (Supplementary Note 4). Local structure combines, with equal weight, the full-field statistics (node count, edge count, mean degree, assortativity, clustering and closeness) and the degree, edge-length and degree-3 angle distributions, so these two descriptions receive one rank. Spatial heterogeneity comprises the short- and long-edge fractions, the nearest-neighbor distance and its distribution, and the Fano factors of the node, short-edge and long-edge fields. Voids comprise the hole density, the median, 90th and 99th percentile hole areas, the hole-count curve and the hole-area distribution. For each group, a group score expresses the difference between a model and the held-out images relative to the difference between the calibration images and the held-out images. Models were ranked within each group and the five ranks were averaged without further weighting. For individual scalar quantities, agreement with experiment is reported as the accuracy $A = 100 \times (1 - |x - x_{\mathrm{Exp}}|/|x_{\mathrm{Exp}}|)$, set to 0 if negative, where $\mathrm{x}_{\mathrm{Exp}}$ is the mean over the held-out images.

### ***Comparison models***

The generator was compared with six models given the same inputs (details in Supplementary Note 3). (i) Mikado (*48–50*): independent, randomly placed and oriented curved wires (worm-like chains (*51*) with persistence length 20 µm) of the manufacturer’s length (30 µm), with the number of wires chosen so that the skeleton length per area equals the experimental value ($0.667\ \mu m\ \mu m^{-2}$); no other quantity was fitted. (ii) Random geometric graph (*52, 53*): uniformly random nodes connected when closer than a cut-off distance. (iii) Waxman graph (*54*): uniformly random nodes connected with a probability that decays exponentially with distance. For (ii) and (iii), parameters were fitted to the calibration images, but after rendering and extraction the match is incomplete: node density and mean degree are 0.13 $\mu m^{-2}$ and 3.93 for RGG and 0.17 $\mu m^{-2}$ and 2.67 for Waxman, compared with 0.26 $\mu m^{-2}$ and 2.70 in the calibration images. (iv) DDPM (*55*): a denoising diffusion probabilistic model trained from scratch on binary patches of the calibration images and used to extend the input outward by RePaint inpainting (*56*). (v) Image quilting (*57*): the output is assembled from overlapping patches of the calibration images, growing outward from the input. (vi) Ablation: the generator with both spatial fields switched off, that is, with the amplitude of the log-density fields, the weight of the spatial long-edge term and the correlation $\rho$ all set to zero.

### ***Hole analysis***

Before hole detection, the wire coverage of each generated image was matched to the mean experimental coverage (27.2%). For Ours, Ablation and Mikado, coverage was matched by filling a fraction of the pixels in a 1-px ring around the rendered skeleton. The DDPM images covered 32.9% of the field, so their coverage was lowered by removing non-skeleton wire pixels at random. Holes were defined as background regions bounded by wires, after excluding a 1-px buffer around the skeleton and any region touching the image border, with area ≥ 80 px (equivalent diameter ≥ 1.96 μm) and solidity (area divided by convex-hull area) ≥ 0.6. Spatial clustering of holes was quantified by dividing each image into non-overlapping $L \times L$ windows and computing the coefficient of variation of hole counts relative to that expected for randomly placed holes (super-Poisson factor). Results for solidity thresholds of 0.5 and 0.7 are given in fig. S22, and the fraction of holes larger than d, $P(D_{eq} > d)$, in fig. S23.

# Supplementary Text

## Supplementary Note 1. Spatial graph generator

### *1.1 Overview*

The generator expands the graph of a small input window into a network that fills a larger field. It combines local rules (degree, edge-length and junction-angle distributions) with two scaling relations that predict the number of nodes and the mean degree of the full field from the observed window. Rules and relations were calibrated on 70 images. Nodes are placed according to a spatially varying density, a long-edge field is generated once, and edges are then placed according to angle, length and position. Algorithm 1 lists the steps and fig. S10 illustrates them. Graphs were extracted from images with StructuralGT[1,2].

### *1.2 Algorithm*

**Algorithm 1. Spatial graph generation**

**Input:** local graph $G_{\mathrm{in}}$ with node positions; output scale $s$; parameters calibrated on the calibration images

**Output:** generated graph $\hat{G}$ with node positions

Set the targets $N^*$, $\bar{k}^*$ and $E^* = N^*\bar{k}^*/2$ (Section 1.3)

Generate the node-density field and the long-edge field $z(c)$ (Section 1.4)

Place $N^*$ nodes on a lattice, weighted by the density field, and build a k-d tree (*58*)

Initialize the edges from a Delaunay triangulation, without edges longer than 15.5 µm

**for** each of 400 Markov-chain sweeps **do**

- select a node $u$ and a candidate $v$ among its nearest neighbors
- score the edge by length, angle and position (Section 1.5)
- reject it if it violates a geometric constraint (Section 1.6)
- otherwise accept or reject it according to the score, and update the node degrees

**end for**

**return** $\hat{G}$

### *1.3 Size targets*

The targets are set by two scaling relations between the observed window and the full field: a power law for the number of nodes and a linear relation for the mean degree. Their coefficients were calibrated once on the 70 calibration images; for a new window, only the window itself is observed. The first relates the number of nodes in the full field to the number of nodes $n_{\mathrm{in}}$ in the input window; the second does the same for the mean degree:

$$N^* = \lambda_N \exp(a + b \ln n_{\mathrm{in}}), \qquad \lambda_N = 1.50 \tag{S1}$$

$$\bar{k}^* = c + d\,\bar{k}_{\mathrm{in}}, \qquad E^* = \frac{N^*\bar{k}^*}{2} \tag{S2}$$

Here $a$, $b$, $c$ and $d$ are the coefficients calibrated on the 70 images.

The factor $\lambda_N$ is needed because a generated graph has more nodes than the graph extracted again from its rendered image. Over the held-out images 71–90 the mean target is 46,957 nodes with a mean degree of 2.645. After rendering and extraction, the generated networks have on average 26,515 nodes and a mean degree of 2.72, close to the calibration images (26,534 nodes, 2.70) to which the generator was calibrated. The held-out images have a lower mean degree ($2.56 \pm 0.09$, compared with $2.70 \pm 0.08$ for the calibration images; mean ± s.d.), so part of the difference between the generator and the held-out images reflects the difference between these two sets.

The descriptor fits in table S1 describe how the experimental networks change with window size. They are not inputs to the generator. Because the relations were calibrated on full 320 × 320 µm calibration images, outputs up to 320 µm lie within the calibrated range and larger outputs are extrapolations.

### ***1.4 Spatial fields***

Nodes are placed on a lattice with spacings of 12 and 8.6 graph units (0.23 and 0.17 µm), and neighboring lattice sites cannot both be occupied. The occupation follows a log-density field made of two Gaussian random fields and conditioned on the density of the input window (parameters in table S3). A second field, $z(c)$, sets where long edges are favored. It is generated once, before the edges are placed, and is not updated afterwards. It has unit variance on a 128 × 128 grid:

$$z = \rho\, G_z + \sqrt{1 - \rho^2}\ \xi_z \tag{S3}$$

where $G_z$ is the density field resampled to that grid, $\xi_z$ is an independent Gaussian random field with a correlation length of 6.0 µm, and $\rho = -0.90$ is the correlation between the two. The base long-edge probability is constant, $p_{\text{long}} = 0.10$.

**Ablation.** The ablated generator has both spatial fields switched off: the amplitudes of the two log-density fields, the weight of the spatial long-edge term and $\rho$ are all zero. It therefore tests the density field and the long-edge field together and does not separate their effects. It is labelled “Ablation” or “No spatial feedback” in the figures.

### ***1.5 Edge placement***

The initial edges come from a Delaunay triangulation of the nodes, without edges longer than 800 units (15.5 µm). The edge set is then updated in 400 sweeps of a Markov chain, in which each node can be joined to any of its 40 nearest neighbors. The number of edges is set by the target $E^*$. The score of an edge is a weighted sum of three terms:

$$S(u, v) = w_l\, S_{\text{len}}(u, v) + w_\theta\, S_\theta(u, v) + w_z\, S_{\text{spatial}}(u, v) \tag{S4}$$

The length term $S_{\text{len}}$ and the angle term $S_\theta$ favor edge lengths and junction angles that are common in the calibration images. The spatial term $S_{\text{spatial}}$ depends on the long-edge field $z(c)$ at the position of the edge and on the base long-edge probability of 0.10. The weights are 1.25, 1.0 and −0.8 (table S3). A further term for wire orientation has zero weight, so the generator does not model preferred orientations. Edges with higher scores are preferred but not always chosen, which keeps the variability of the generated networks.

### ***1.6 Geometric constraints***

A proposed edge is rejected if it joins a node to itself, repeats an existing edge, crosses an accepted edge, or passes within 8 units (0.16 µm) of a node that it does not join. Crossings are found by spatial hashing followed by segment-intersection tests. Crossings and duplicates account for most rejections (fig. S11A).

# Supplementary Note 2. Descriptors and similarity measures

## *2.1 Graph descriptors*

For a graph $G = (V,E)$ with node positions $\mathbf{p}$, the local descriptors are the node degree $k_i$, the edge length and the angle between two edges $\mathbf{e}_1$ and $\mathbf{e}_2$ that share a node:

$$l_{uv} = \|\mathbf{p}_u - \mathbf{p}_v\|_2, \qquad \theta = \cos^{-1}\left(\frac{\mathbf{e}_1 \cdot \mathbf{e}_2}{\|\mathbf{e}_1\|\|\mathbf{e}_2\|}\right) \tag{S5}$$

Network-level descriptors are the mean degree, the degree assortativity,[4] the clustering coefficient,[5] the closeness centrality[6] and the eigenvector centrality.[7]

Lengths stored in graph coordinates were converted with 320 µm = 16,510 units (0.01938 µm per unit). In rendered images one pixel is 320/1651 = 0.194 µm.

## *2.2 Two sets of experimental graphs*

The scaling analysis (Fig. 1, d to f, fig. S2 and table S1) has a node density of 0.343 $\mu m^{-2}$ and a mean degree of about 2.85 at 320 µm. The graphs used to benchmark the models have fewer nodes: the calibration images contain 26,534 nodes on average (0.259 $\mu m^{-2}$), with a mean degree of 2.70. Absolute values should therefore be compared within one set only.

## *2.3 Cumulative distributions*

The empirical cumulative distribution (CDF) of a descriptor with samples $x_1,\ldots,x_n$ is

$$\hat{F}(x) = \frac{1}{n}\sum_{i=1}^{n} \mathbf{1}\,(x_i \leq x) \tag{S6}$$

For a set of $M$ graphs, the mean CDF and its standard deviation were computed on a shared grid:

$$\bar{F}(x) = \frac{1}{M}\sum_{g=1}^{M} \hat{F}_g(x), \qquad \sigma_F(x) = \sqrt{\frac{1}{M-1}\sum_{g=1}^{M}\left(\hat{F}_g(x) - \bar{F}(x)\right)^2} \tag{S7}$$

## *2.4 Distances between distributions*

Three measures of the difference between two distributions were computed: the maximum vertical distance (Kolmogorov–Smirnov type[8]), the area between the CDFs normalized by the descriptor range, and the first-order Wasserstein distance:[9]

$$D_{\mathrm{KS}} = \max_{x}|\bar{F}_1(x) - \bar{F}_2(x)| \tag{S8}$$

$$S_{\mathrm{CDF}} = \max\left(0,\ 1 - \frac{1}{x_{\max} - x_{\min}}\int |\bar{F}_1(x) - \bar{F}_2(x)|dx\right) \tag{S9}$$

$$W_1(P,Q) = \int \left|F_P(x) - F_Q(x)\right|dx \tag{S10}$$

Smaller $D_{\mathrm{KS}}$ and $W_1$ and larger $S_{\mathrm{CDF}}$ mean closer agreement. The agreement within the experimental spread is the fraction of the $n_x$ grid points at which the model lies within $\lambda$ standard deviations of the experiment, with $\lambda = 1$, 2 or 3:

$$S_{\mathrm{band}} = \frac{1}{n_x} \sum_x \mathbf{1}\left( \left| \bar{F}_{\mathrm{model}}(x) - \bar{F}_{\mathrm{Exp}}(x) \right| \leq \lambda\, \sigma_{\mathrm{Exp}}(x) \right) \tag{S11}$$

### ***2.5 Short and long edges***

Edges were divided into short, intermediate and long by two length thresholds set from experimental graphs. The same absolute thresholds were then applied to all models. Two pairs of thresholds are used, one for each set of graphs (Section 2.2):

- comparison of experiment with Mikado (Fig. 1b, figs. S4 and S9): 1.43 µm and 3.02 µm, the 60th and 90th percentiles of the experimental edge lengths ($Q_{60}$ and $Q_{90}$), on a 32 × 32 grid of 10 µm cells;
- generator and comparison of all models (fig. S15): 1.55 µm and 3.41 µm, from the calibration images.

For a node $v$, the long-edge share is the fraction of its edges that are long:

$$p_{\mathrm{long}}(v) = \frac{N_{\mathrm{long}}(v)}{\deg(v)} \tag{S12}$$

### ***2.6 Spatial variation***

The variation of a density among windows is measured by the coefficient of variation, CV (standard deviation divided by mean), and by the Fano factor[10] (variance of the counts divided by their mean), which equals 1 for randomly placed items. Similarity between neighboring windows is measured by Moran’s $I$.[11] A deviation from a null model is given as

$$Z = \frac{x_{\mathrm{Exp}} - \mu_{\mathrm{null}}}{\sigma_{\mathrm{null}}} \tag{S13}$$

where $\mu_{\mathrm{null}}$ and $\sigma_{\mathrm{null}}$ are the mean and standard deviation over the null graphs. The CV of a count also depends on its mean, because counting noise is larger when a window contains fewer items. This matters for long edges, whose number differs between the experiment and Mikado (fig. S15b).

For the autocorrelation length, $p_{\mathrm{long}}$ was mapped onto a 64 × 64 grid $f(\mathbf{x})$, and

$$C(r) = \langle f(\mathbf{x})\, f(\mathbf{x} + \mathbf{r}) \rangle_{|\mathbf{r}|=r} \tag{S14}$$

was averaged over directions. The autocorrelation length $\xi$ is the smallest $r$ at which $C(r) < 1/e$.

### ***2.7 Agreement with experiment***

Single quantities are compared by the accuracy defined in Methods,

$$A = 100 \times \max\left( 0,\ 1 - \frac{\left| x - x_{\mathrm{Exp}} \right|}{\left| x_{\mathrm{Exp}} \right|} \right) \tag{S15}$$

where $x_{\text{Exp}}$ is the mean over the held-out images. It is used in Fig. 2I and figs. S17C, S19C and S21.

The spatial similarity in fig. S11F is a range-normalized score. With $d$ the distance of a data set to the experimental reference, and $d_{\text{min}}$ and $d_{\text{max}}$ the smallest and largest distances among all data sets,

$$\text{Similarity} = 100 \times \left(1 - \frac{d - d_{\text{min}}}{d_{\text{max}} - d_{\text{min}}}\right) \tag{S16}$$

It is a relative score and cannot be compared with $A$.

## Supplementary Note 3. Comparison models

All models were given the central 32 × 32 µm region of a held-out image and produced a 320 × 320 µm output. Outputs were rendered as binary images with 1.2 px lines, the input region was replaced by the experimental pixels, and graphs were extracted with the same StructuralGT settings as for the experimental images. Parameters were estimated from the 70 calibration images only; the main ones are listed in table S3.

**Number of outputs.** Every model contributes one output for each of the 20 held-out images 71–90. All 90 images are from the same film.

**Mikado (independent curved fibers).**[12–14] This model asks how much of the experimental structure is explained by wires placed independently at random. Each wire is 30 µm long (manufacturer’s value) and bends as a worm-like chain[15] with a persistence length of 20 µm, chosen so that the curvature of the extracted edges matches the experiment. Wire centers and orientations are uniformly random. The only parameter fitted to the amount of wire is the number of wires per area, 0.0289 $\mu m^{-2}$, set so that the skeleton length per area of the extracted graph matches the experimental value of 0.667 $\mu m\ \mu m^{-2}$ (within about 4%; fig. S5e). Node density, endpoint fraction, coverage and all other quantities are outcomes. The same parameters were used for all Mikado graphs in this work, including the 100 graphs in Fig. 1B and figs. S4–S9. A version in which the wire density varies smoothly in space (log-Gaussian Cox process[16]) was also tested. Its best fit to the experimental density variation within 320 µm images had zero variation, so it reduced to the uniform model.

**Random geometric graph (RGG).** [17,18] Nodes are placed uniformly at random, and every pair closer than a cut-off distance is joined by a straight edge. The node density is 0.0716 $\mu m^{-2}$ and the cut-off 7.0 µm, fitted to the calibration images. Rendering turns edge crossings into additional nodes, so the extracted graph differs from the original one. After extraction the RGG has 0.13 nodes per $\mu m^2$ and a mean degree of 3.93, compared with 0.26 $\mu m^{-2}$ and 2.70 for the calibration images (fig. S16d); the fit therefore does not reproduce these two quantities.

**Waxman graph.**[19] Nodes are placed uniformly at random, and pairs are joined with a probability that decreases exponentially with distance. This gives a smoother edge-length distribution than RGG. Parameters were chosen in the same way as for RGG. After extraction the mean degree matches the calibration images (2.67), but the node density is lower (0.17 $\mu m^{-2}$).

**Diffusion model (DDPM).** A denoising diffusion probabilistic model[20] with a two-dimensional U-Net[21] was trained from scratch on 256 px binary patches (49.6 µm) of the calibration images, with a batch size of 4, a learning rate of $10^{-4}$, an exponential moving average with decay 0.9999, 1,000 diffusion steps and a squared-cosine noise schedule. Training was stopped by validation patience at step 36,000. The input was extended outward by RePaint inpainting[22] with 20 DDIM steps[23] in 64 px (12.4 µm) windows. Regions already generated were kept fixed. These windows are smaller than the holes of more than 15 µm analyzed in Fig. 3e, so the low number of such holes in the DDPM outputs may partly reflect the sampling window.

**Image quilting.** [24] The output is built outward from the input by placing 156 px patches (30.2 µm) of the calibration images with an overlap of 26 px (5.0 µm). Each new patch is chosen from 5,000 candidates by its mismatch with the region already filled; flips are allowed and 90° rotations are not. Seams are cut along the path of least mismatch.

**Ablation.** The generator with the density field and the spatial long-edge term both switched off (Section 1.4).

## Supplementary Note 4. Group scores and ranking

Descriptors were divided into five groups:

- **Local structure:** the mean of two scores with equal weight, one for full-field statistics (node count, edge count, mean degree, assortativity, clustering and closeness) and one for the degree, edge-length and degree-3 angle distributions;
- **Size scaling:** mean degree, assortativity, clustering and closeness in windows of 32, 64, 160 and 320 µm side;
- **Spatial heterogeneity:** short- and long-edge fractions, nearest-neighbor distance and its distribution, and Fano factors of nodes, short edges and long edges;
- **Fourier spectrum:** low- and high-frequency fractions, anisotropy, coverage, and radial and angular spectra;
- **Voids:** hole density, median, 90th and 99th percentile hole areas, hole-count curve and hole-area distribution.

**Scores.** Every group is scored against the held-out images 71–90. The score is the difference between a model and the held-out images divided by the corresponding difference between the calibration images 1–70 and the held-out images. Lower is better, and a score near 1 means that the model differs from the held-out images about as much as another set of images of the same film does. The Experiment row of table S2 is this calibration-versus-held-out comparison.

**Ranks.** Models were ranked within each group, and the five ranks were averaged without weighting. The generator has the best mean rank (1.40), and it remains first when any one of the five groups is left out. It also remains first if local structure is ranked by the full-field statistics alone (mean rank 1.20) or by the distributions alone (1.60). Some differences between neighboring models are small: 1.04 versus 1.08 (DDPM) for size scaling, 1.92 versus 2.00 (ablation) for spatial heterogeneity, and 1.17 versus 1.11 (Mikado) for the Fourier spectrum.

**Local structure.** Image quilting has the best score (1.23), followed by the generator (1.44) and the ablation (1.53). The full-field statistics are matched best by the generator (1.32, compared with 1.54 for quilting and 1.62 for the ablation). The distributions are matched best by quilting (0.91), followed by the ablation (1.44) and the generator (1.55). Among the distributions, the generator is closer to the held-out images than the ablation in degree (1.26 versus 1.35) and edge length (1.90 versus 1.95), and the ablation is closer in the degree-3 angle (1.03 versus 1.49).

## Supplementary Note 5. Hole analysis

Hole detection is described in Methods. The DDPM images covered 32.9% of the field before matching, more than the experimental 27.2%, so their coverage was lowered by removing non-skeleton wire pixels at random; for the other models it was raised by filling part of a 1 px ring around the skeleton (Mikado, for example, covered 18.3% before matching). Hole size is reported as the equivalent diameter $D_{\mathrm{eq}} = 2(\mathrm{area}/\pi)^{1/2}$; the minimum area of 80 px corresponds to 1.96 μm. Holes that touch the image border were excluded because their size is unknown. Solidity, the area of a hole divided by the area of its convex hull, separates compact holes (close to 1) from branched voids. Densities of large holes are given per $mm^2$ of film and not as a fraction of all holes, because the fraction depends on how many small holes a model produces (Fig. S23). Over the 20 fields (2.05 $mm^2$), the number of holes larger than 15 μm is 199 in the experiment, 182 for the generator, 71 for Mikado, 23 for DDPM and 8 for the ablation.

The clustering of holes is measured by the super-Poisson factor

$$\frac{\mathrm{CV}}{\mathrm{CV}_{\mathrm{Poisson}}}, \qquad \mathrm{CV}_{\mathrm{Poisson}} = \frac{1}{\sqrt{\langle n \rangle}} \tag{S17}$$

where CV is the coefficient of variation of the hole counts $n$ among windows. Randomly placed holes give a value of 1. Intervals are 5–95% bootstrap intervals over images.[3]

**Two hole-size measures.** The hole-size match in Fig. 2I uses the median hole area in pixels, without coverage matching or a size limit; Mikado reaches an accuracy of 66%. Fig. S19C uses the median $D_{\mathrm{eq}}$ after coverage matching, for holes of at least 80 px and solidity $\geq 0.6$; there Mikado reaches 99%. The low value in Fig. 2I thus reflects small voids and wire coverage, and disappears once coverage is matched.

# Supplementary Figures

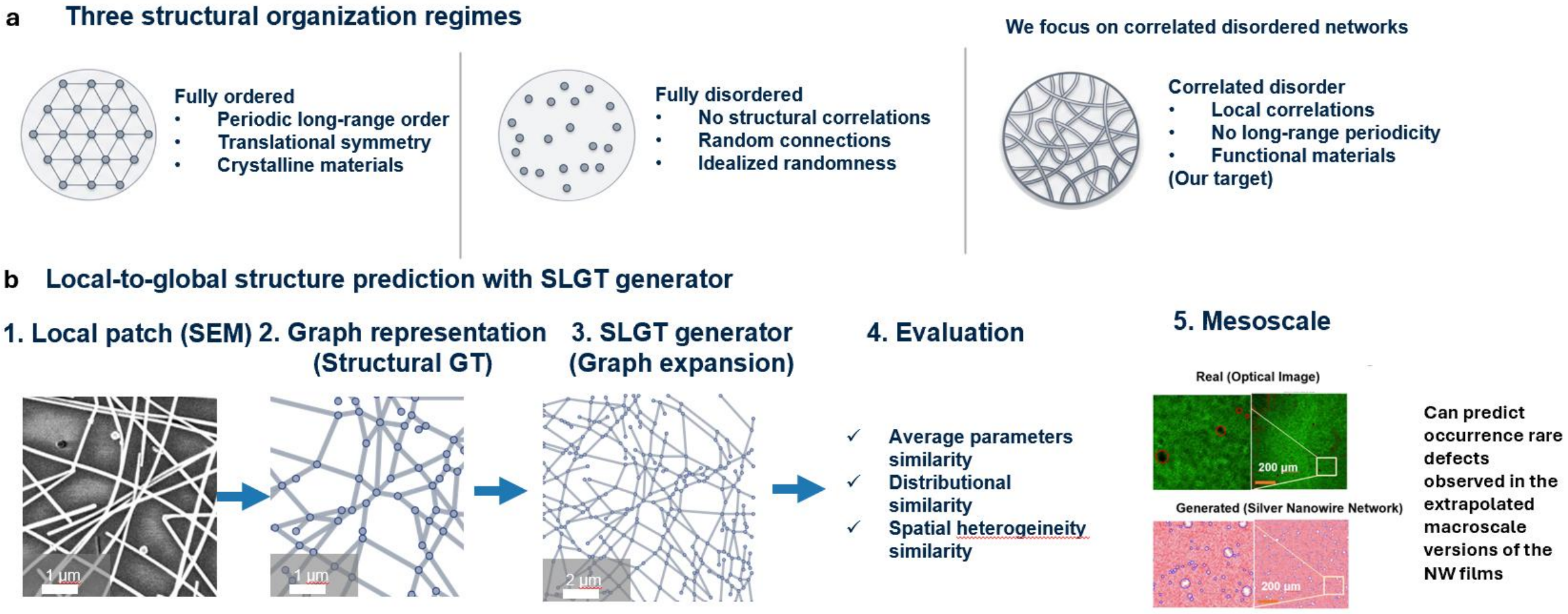

**Figure S1 | Correlated-disordered networks and the local-to-global workflow.** (**a**) Three structural regimes: fully ordered materials with periodic long-range order, fully disordered systems without spatial correlation, and correlated-disordered networks, which have local correlations but no long-range periodicity. AgNW films belong to the third class. (**b**) Prediction workflow. A local SEM image is converted into a graph, the generator (SLGT) expands it to a larger network, and the result is compared with large-area experimental images.

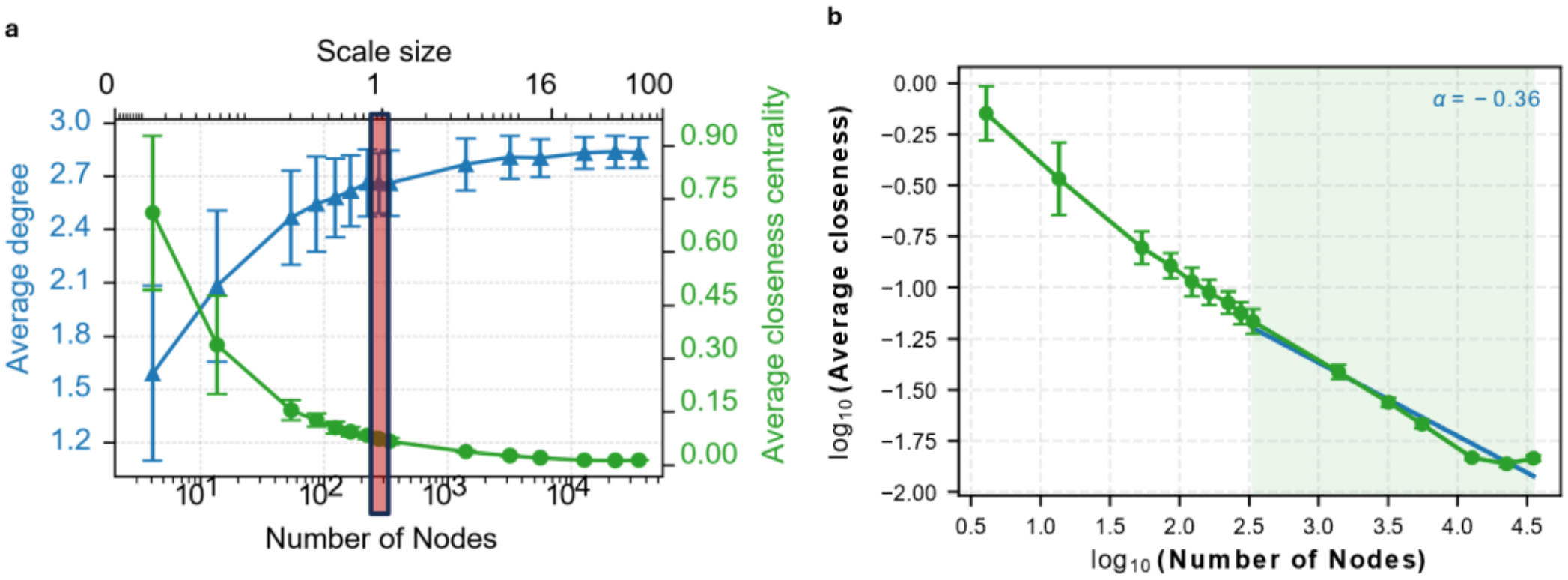

**Figure S2 | Scaling of graph descriptors and choice of the input window.** (**a**) Mean degree (blue) and mean closeness centrality (green) versus number of nodes in nested windows (mean ± s.d. across images). Top axis, scale $s$; the leftmost label corresponds to $s = 0.001$, the smallest window. The red bar marks the 32 × 32 µm window ($s = 1$) used as generator input, where the mean degree begins to level off and the graph still contains several hundred nodes. (**b**) Closeness centrality versus number of nodes on logarithmic axes. The line is a power-law fit to the windows with $s \geq 1$ (shaded; $N \geq 338$), with exponent $\alpha = -0.36$ ($R^2 = 0.982$). The largest window lies above the fit. All fits are given in Table S1.

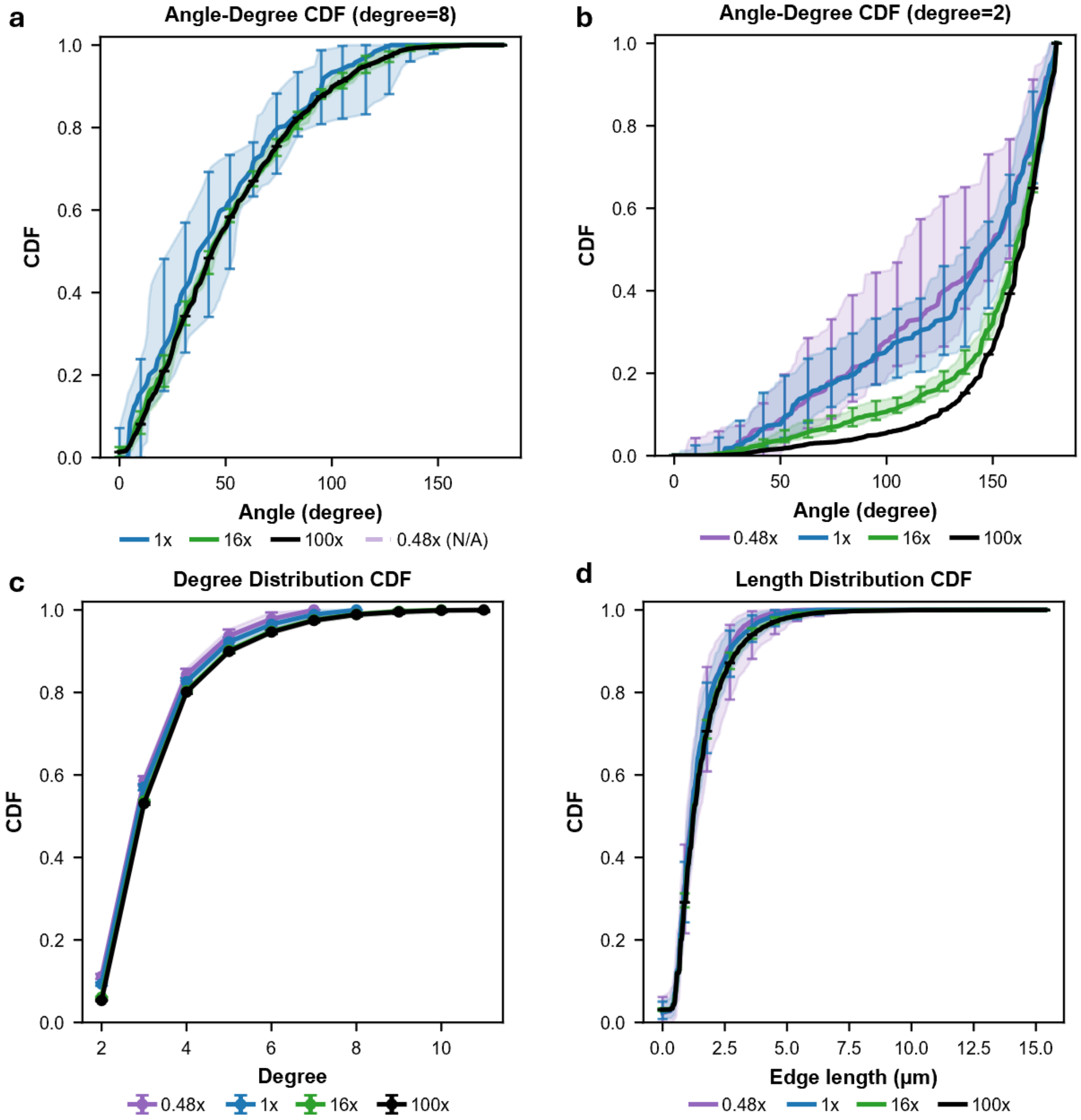

**Figure S3 | Local distributions at different window sizes.** Edge-length and degree distributions change little with window size, whereas the junction-angle distribution depends on node degree and, for degree-2 nodes, on window size. (**a**, **b**) Junction angles at nodes of degree 8 (**a**) and degree 2 (**b**); no degree-8 nodes occur at 0.48×. (**c**) Node degree, shown from degree 2 upward. (**d**) Edge length. Colors, window area relative to the $32 \times 32$ μm window (0.48× to 100×); bands and error bars, s.d. across images.

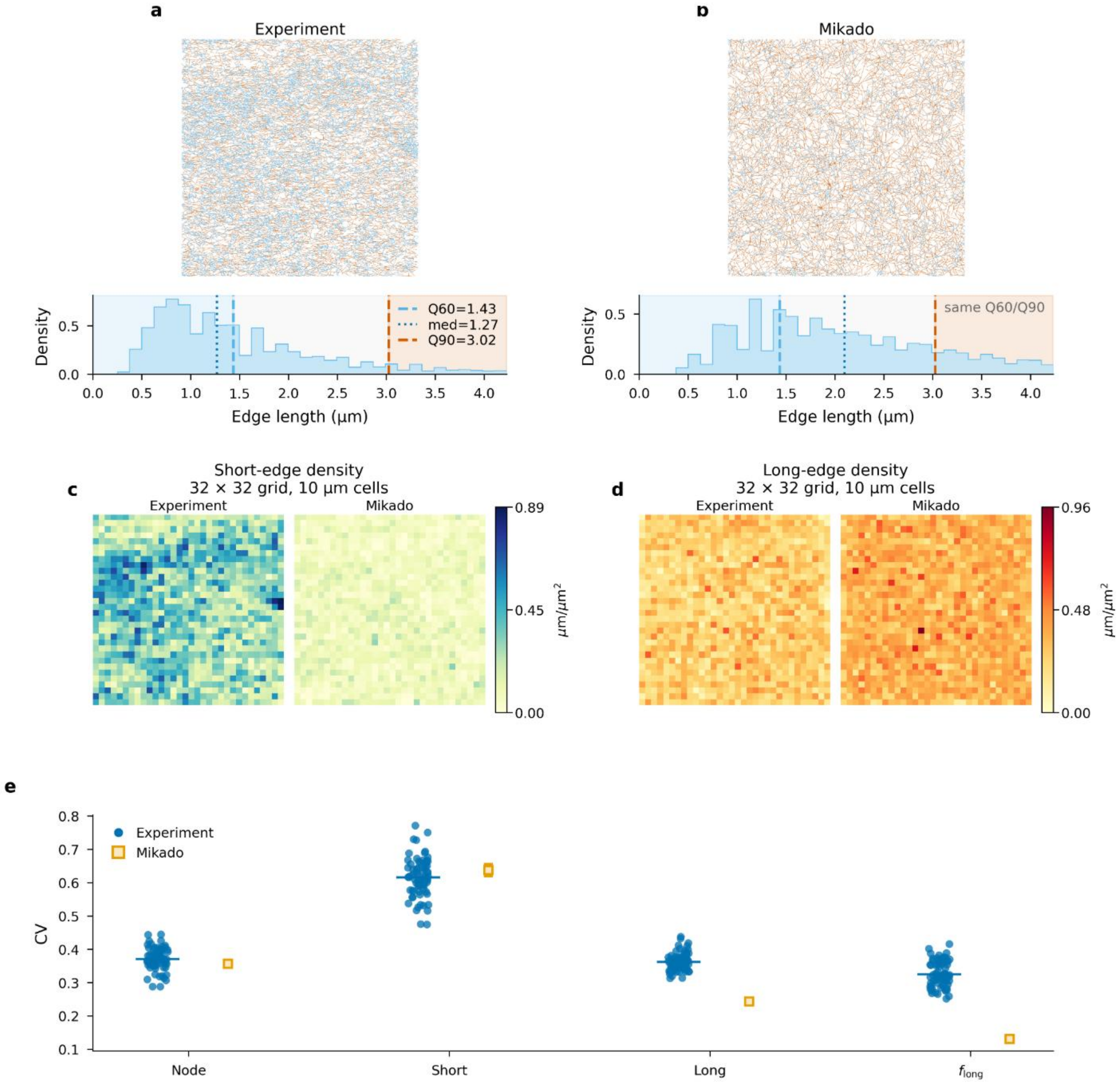

**Figure S4 | Spatial organization of short and long edges.** (**a**) Experimental graph with edges colored by length (blue, short; orange, long; gray, intermediate) and its edge-length distribution. Lengths are in graph units (1 unit = 0.0194 µm): the thresholds 74 and 156 are 1.43 µm ($Q_{60}$) and 3.02 µm ($Q_{90}$), and the median of 65 is 1.26 µm. (**b**) Mikado graph with the same thresholds; its median edge length is larger. (**c**, **d**) Length density of short edges (**c**) and long edges (**d**) on a 32 × 32 grid of 10 µm cells, with a common color scale for experiment and Mikado. (**e**) Coefficient of variation (CV) across cells of the node density, short-edge density, long-edge density and long-edge fraction. Blue, individual experimental graphs ($n = 70$) and their mean; orange, Mikado mean ± s.d. ($n = 100$). At this cell size the node and short-edge CVs are similar in experiment and Mikado, whereas the long-edge CVs are higher in the experiment. Mikado contains more long edges per area, which by itself lowers its long-edge CV.

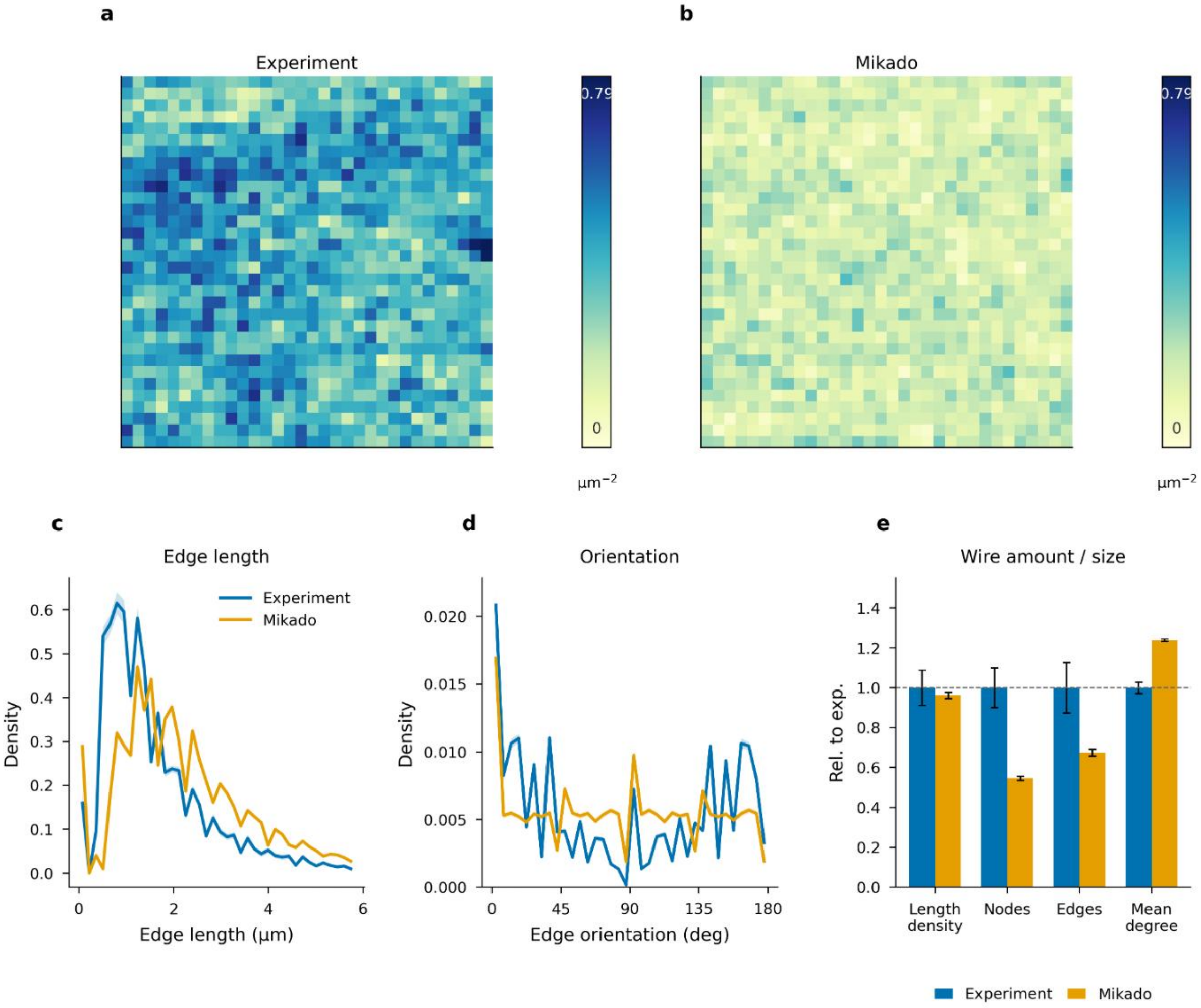

**Figure S5 | Construction and validation of the Mikado model.** (**a**, **b**) Node density of an experimental graph (**a**) and a Mikado graph (**b**) on the same color scale. (**c**) Edge-length distributions, in graph units (1 unit = 0.0194 μm). (**d**) Edge orientations. The experiment has preferred orientations; Mikado is isotropic apart from pixelation peaks near 0° and 90°. (**e**) Wire length per area, number of nodes, number of edges and mean degree relative to the experimental mean (mean ± s.d.). Wire length was matched and agrees within about 4%. The other quantities are outcomes: Mikado has about 54% of the experimental nodes, 67% of the edges and 124% of the mean degree.

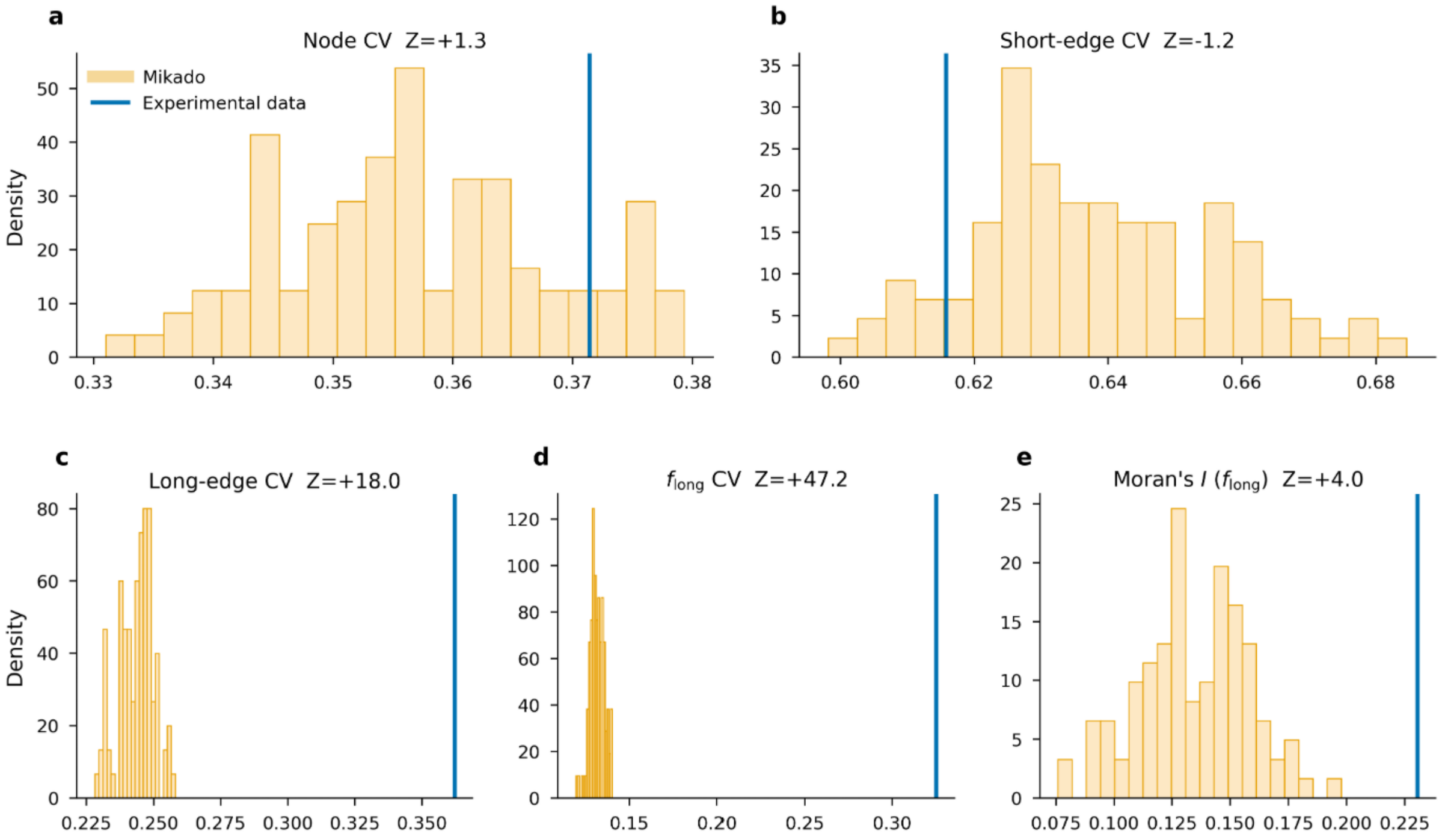

**Figure S6 | Experimental values within the Mikado distributions.** Histograms, one spatial metric for 100 Mikado graphs; blue line, mean of 70 experimental graphs ($32 \times 32$ grid). (**a**) Node CV ($Z = +1.3$). (**b**) Short-edge CV ($Z = -1.2$). (**c**) Long-edge CV ($Z = +18.0$). (**d**) CV of the long-edge fraction ($Z = +47.2$). (**e**) Moran’s $I$ of the long-edge fraction ($Z = +4.0$). Node and short-edge variation fall inside the Mikado range; the three long-edge metrics lie outside it.

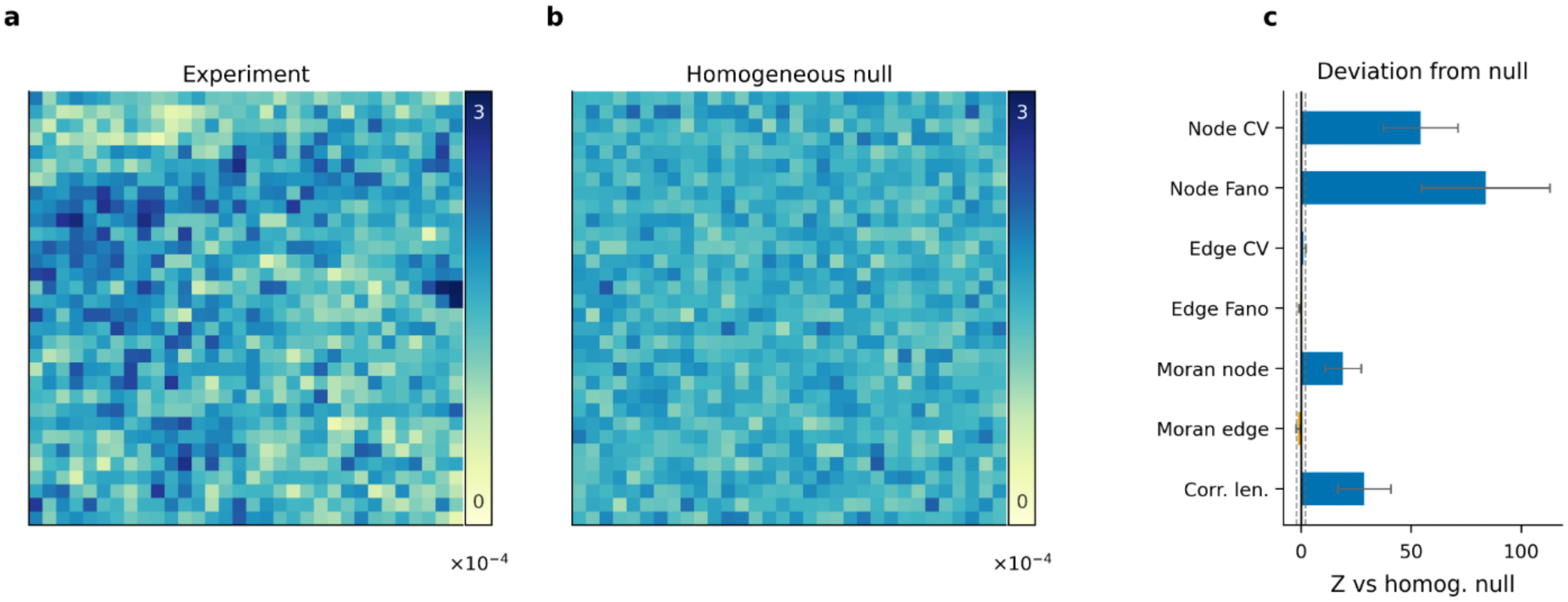

**Figure S7 | Node clustering compared with uniformly placed nodes.** Ten null graphs were made for each experimental graph by placing its nodes uniformly at random while keeping the number of nodes, the number of edges and the degree of every node. (**a**) Experimental node density. (**b**) Null node density, same color scale. (**c**) *Z*-scores against the null (mean ± s.d. over 70 graphs). All node metrics are far above 2, so experimental nodes are clustered. Edge metrics are near 0 because, once nodes and degrees are fixed, edge density follows node placement. Corr. len., correlation length of the node density.

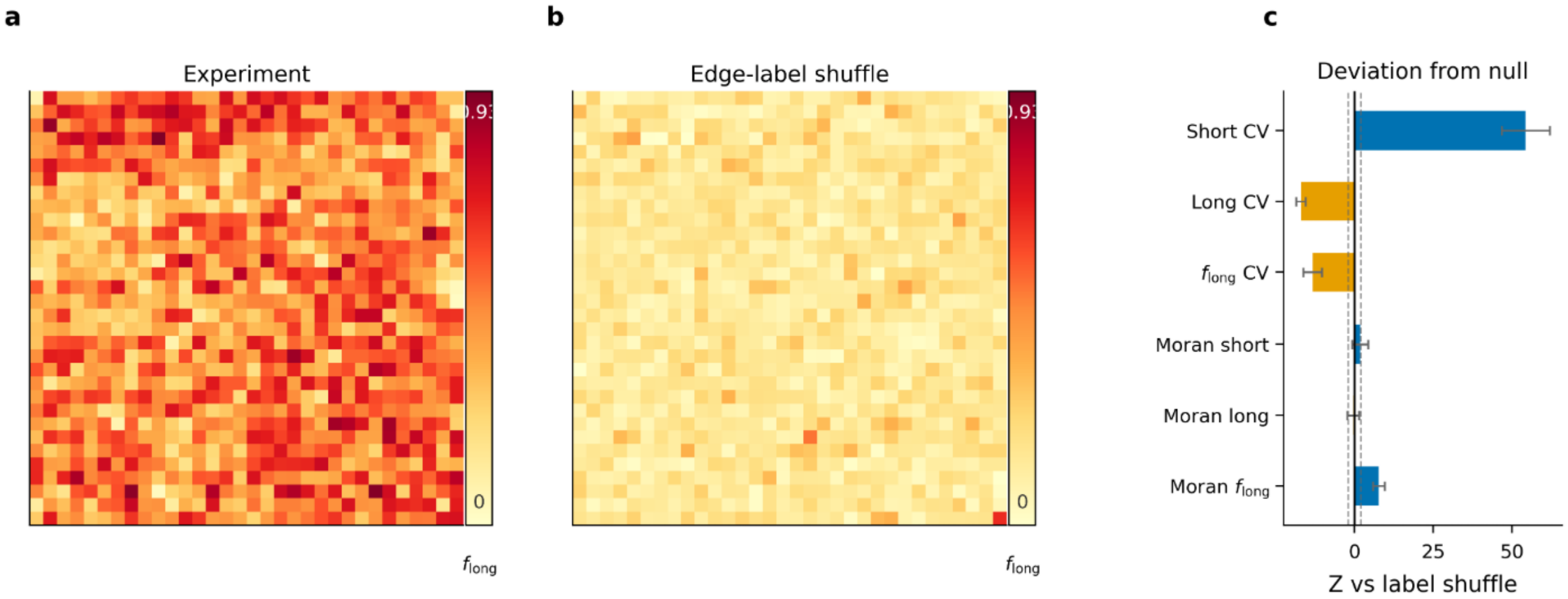

**Figure S8 | Edge-length organization compared with randomly relabeled edges.** The experimental graph is kept and only the labels short, intermediate and long are shuffled among its edges (500 shuffles per graph). (**a**) Experimental long-edge fraction. (**b**) One shuffled realization. (**c**) *Z*-scores against the shuffles (mean ± s.d. over 70 graphs). Short-edge density varies more than for random labels. Long-edge density and long-edge fraction vary less, but the long-edge fraction has positive spatial autocorrelation: within the fixed geometry, long edges are spread more evenly from cell to cell and still form spatially correlated regions.

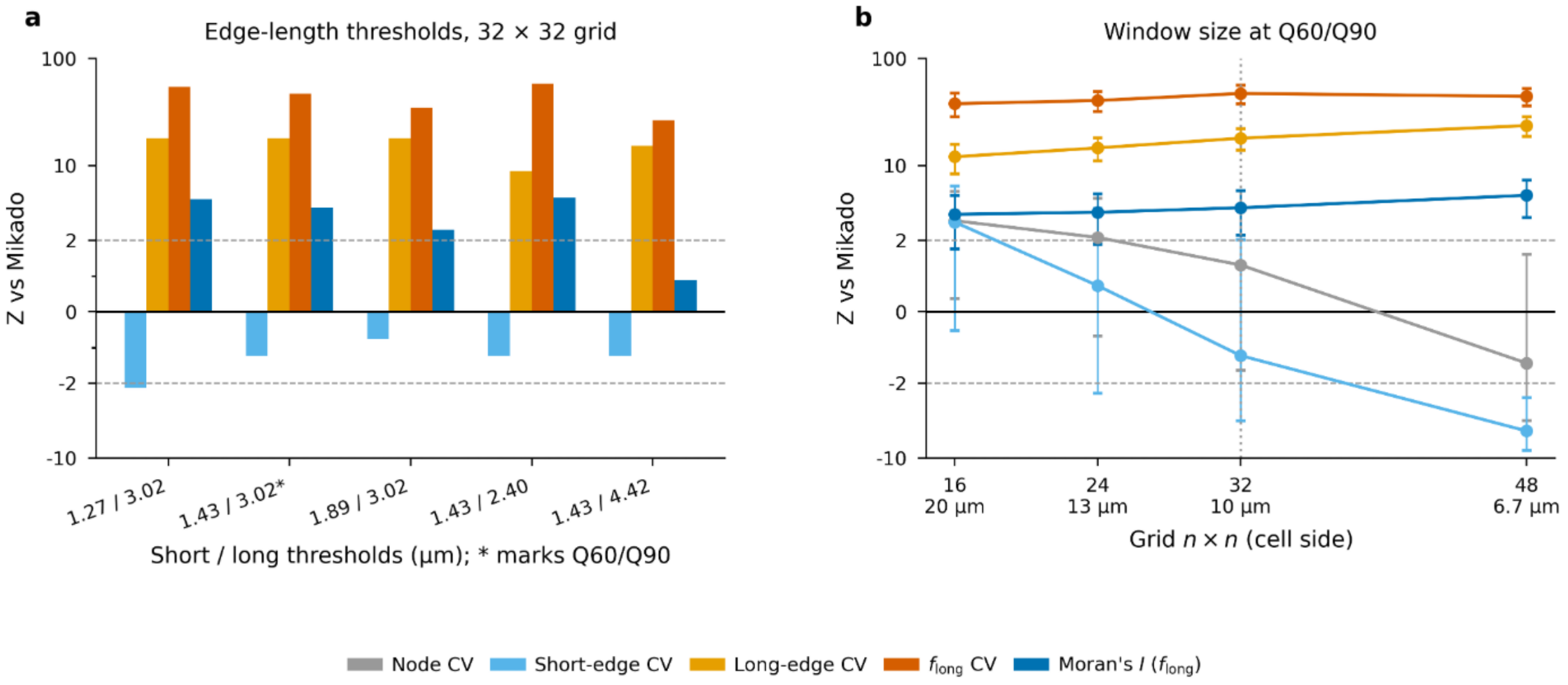

**Figure S9 | Dependence on edge-length thresholds and cell size.** $Z$-scores against Mikado for five pairs of short/long thresholds (**a**) and for grids of 16 × 16 to 48 × 48 cells (**b**). Long-edge density and long-edge fraction vary more than in Mikado in every case ($Z > 8$). Moran’s $I$ of the long-edge fraction stays above 2 except for a long-edge threshold of 4.42 µm. The results for nodes and short edges depend on cell size: both lie near or within ±2 for cells of 10 and 13 µm, rise to about +3 for 20 µm cells, and the short-edge value falls to about −5.5 for 6.7 µm cells. Dashed lines, $|Z| = 2$; dotted line, grid used in Fig. 1b.

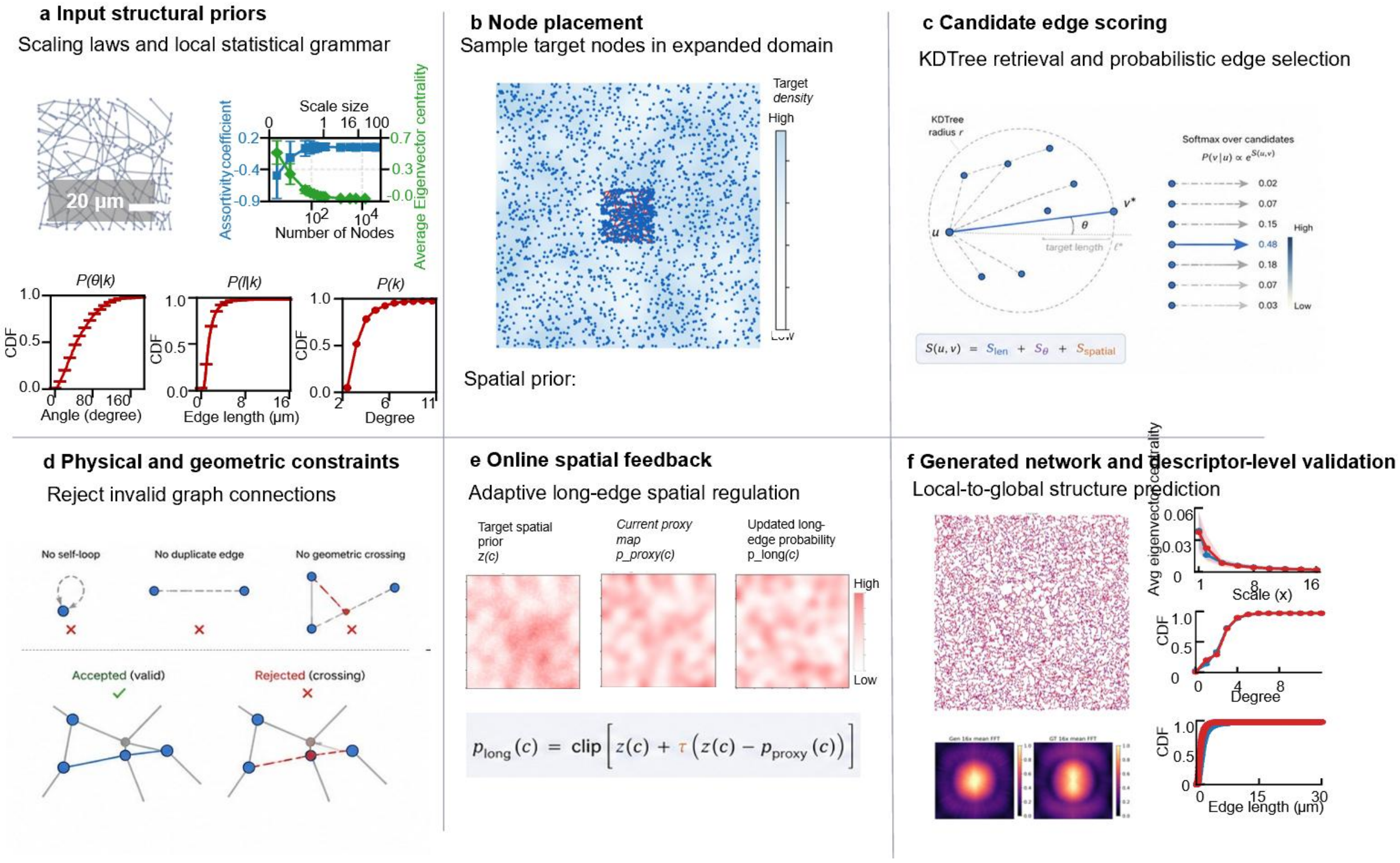

**Figure S12 | Workflow of the graph generator.** (**a**) Inputs: scaling of graph descriptors and local distributions of junction angle, edge length and degree. (**b**) Node placement in the expanded domain around the input region. (**c**) Candidate edges are retrieved with a k-d tree and scored by length, angle and position. (**d**) Self-loops, duplicate edges and crossings are rejected. (**e**) Spatial control of long edges by the field $z(c)$, which is generated once, before the edges are placed. (**f**) Generated network and its comparison with experiment.

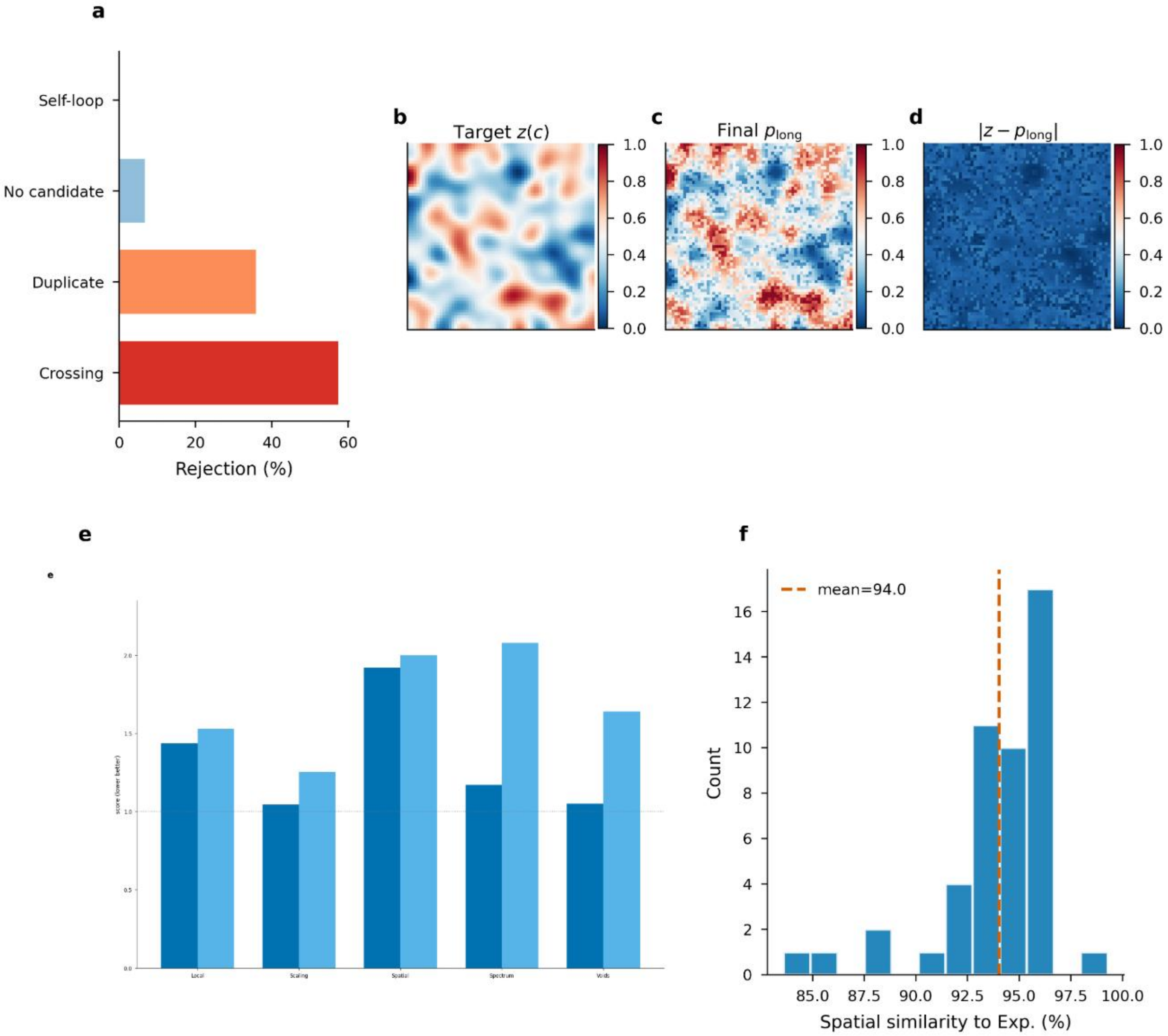

**Figure S12 | Constraints, spatial field, ablation and seed stability of the generator.** (**a**) Rejected edge proposals by reason. Crossings (about 57%) and duplicates (about 36%) account for most rejections. (**b–d**) Target field $z(c)$ (**b**), long-edge field after generation (**c**) and their absolute difference (**d**), shown on a scale from 0 to 1. (**e**) Scores of the generator and the ablation in the five groups of table S2 (lower is better; dotted line, difference between calibration and held-out images). The generator is better in every group; the largest differences are in the Fourier spectrum and voids, and the difference in spatial heterogeneity is small (1.92 versus 2.00). (**f**) Spatial similarity to the experimental network for 48 random seeds (mean 94.0%; Supplementary Note 2.7).

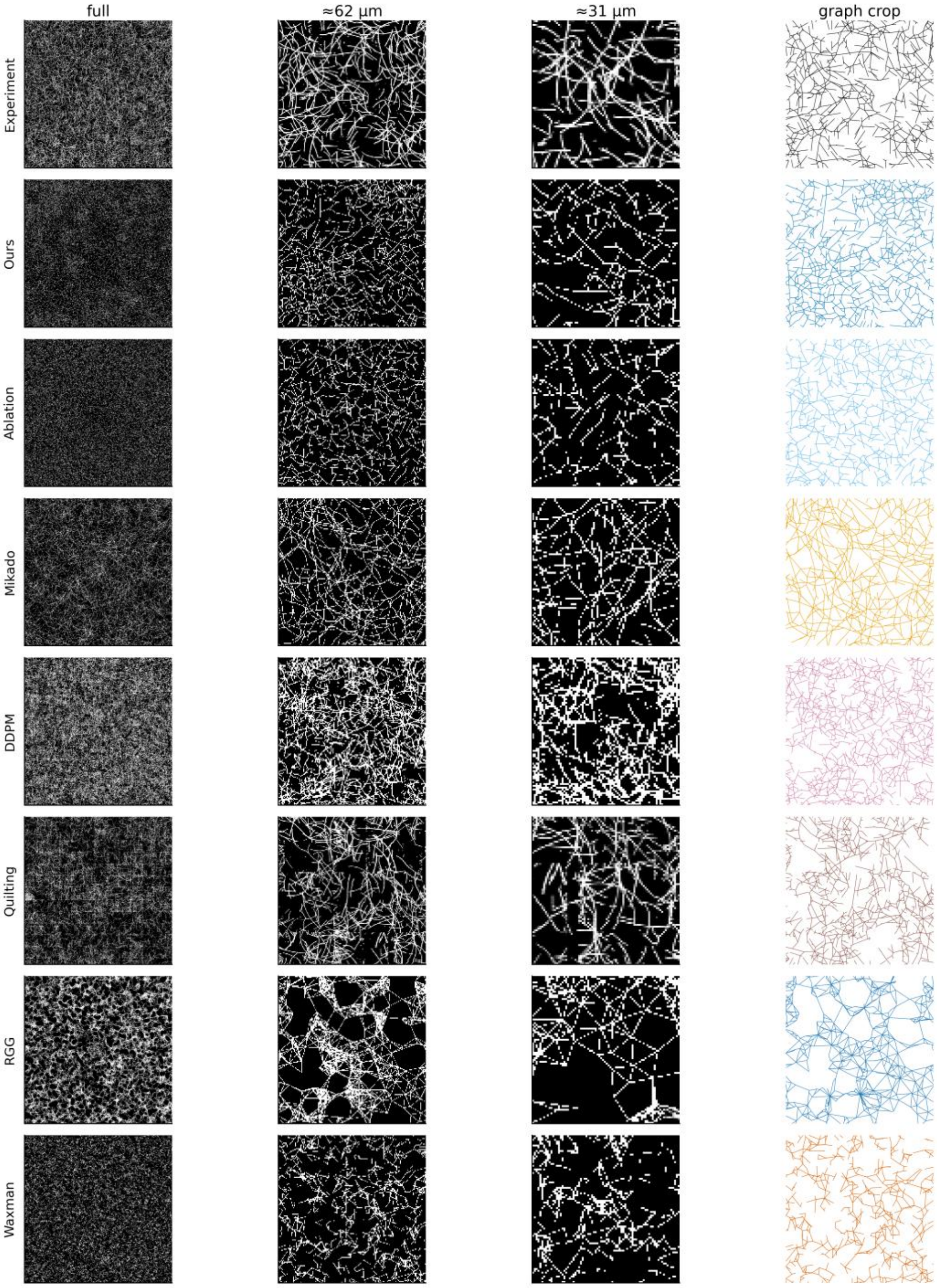

**Figure S12 | Gallery of all models.** Held-out image 72 (top row) and one output of each model for the same input. Columns: full 320 µm field, crops of about 62 µm and 31 µm, and extracted graph. The generator draws straight edges between nodes, which appear as short straight segments in the 31 µm crop.

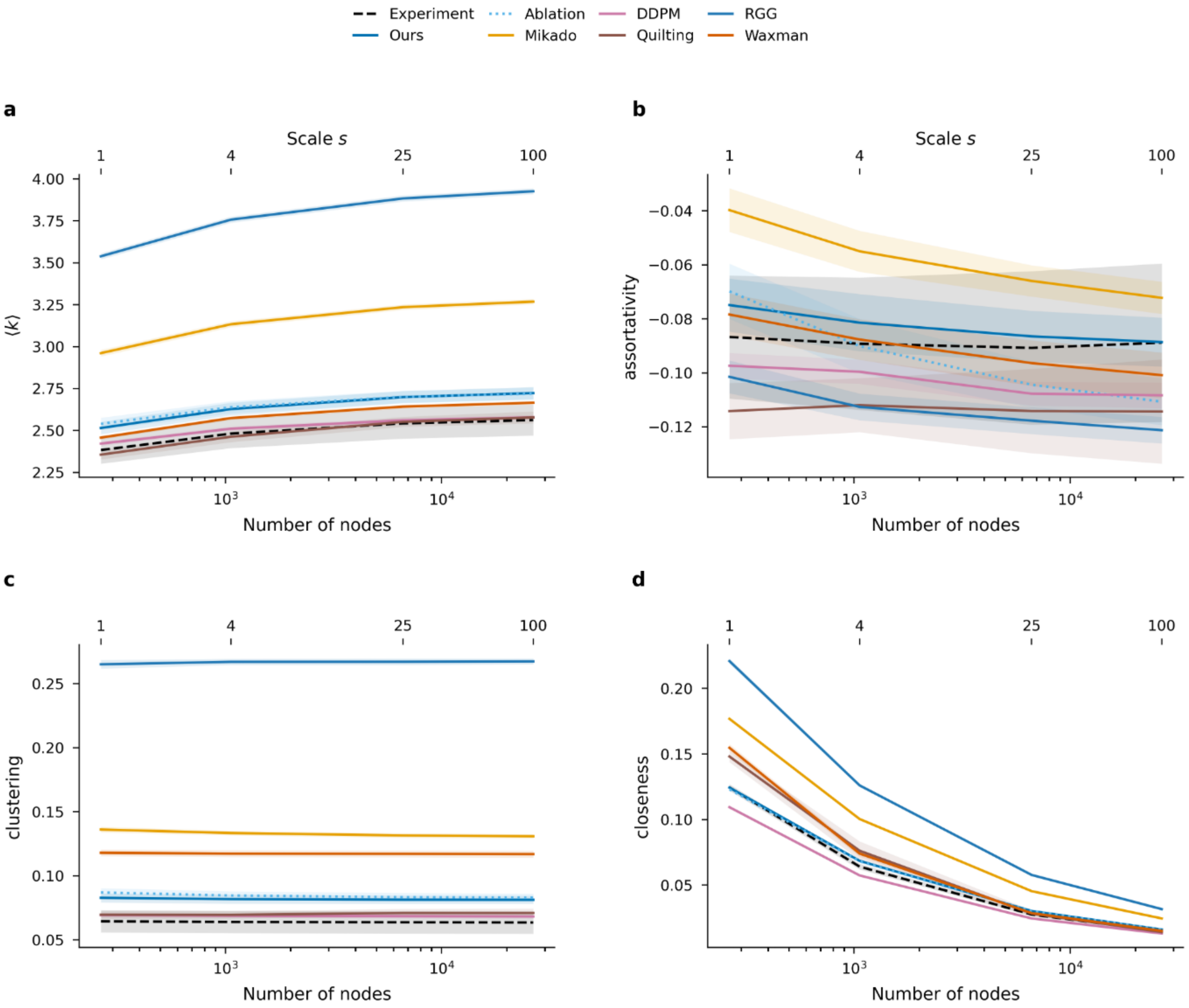

**Figure S13 | Graph descriptors versus network size for all models.** Mean degree (**a**), assortativity (**b**), clustering coefficient (**c**) and closeness centrality (**d**) versus number of nodes. The top axis gives the linear magnification $\sqrt{s}$ (1, 2, 5 and 10, i.e. $s = 1$, 4, 25 and 100). Lines, mean; bands, ± 1 s.d. across graphs. The generator follows the experimental trends; at full size it matches the assortativity, but its mean degree is about 6% and its clustering about 30% higher than in the held-out images. DDPM and image quilting are closer to the held-out images in mean degree and clustering. RGG and Mikado have too high a mean degree and clustering, and Waxman too high a clustering. RGG is the uppermost blue line in **a**, **c** and **d** and the lowest line at full size in **b**.

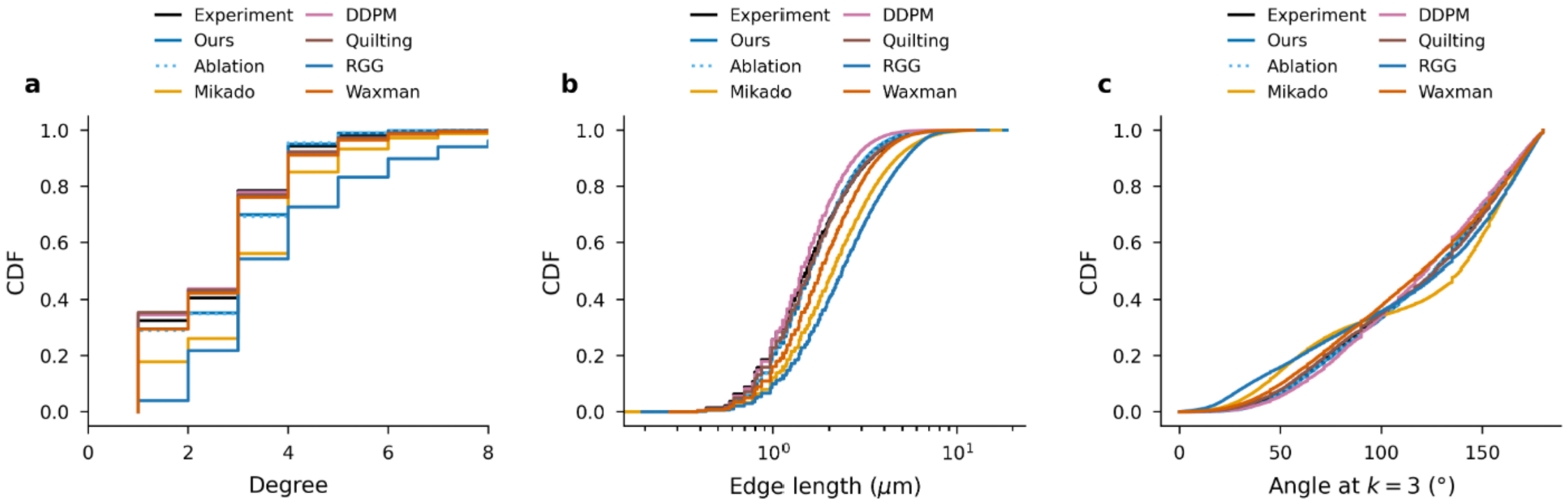

**Figure S14 | Local distributions for all models.** Cumulative distributions of node degree (**a**), edge length (**b**) and junction angle at degree-3 nodes (**c**), pooled over all graphs of each model. The generator follows the edge-length and angle distributions of the held-out images closely but has fewer nodes of degree 3 or less (70% versus 78%). DDPM, image quilting and Waxman are closer in degree; Waxman has too few short edges, and Mikado has too few short edges and a distorted angle distribution. RGG (blue) deviates most in degree and edge length.

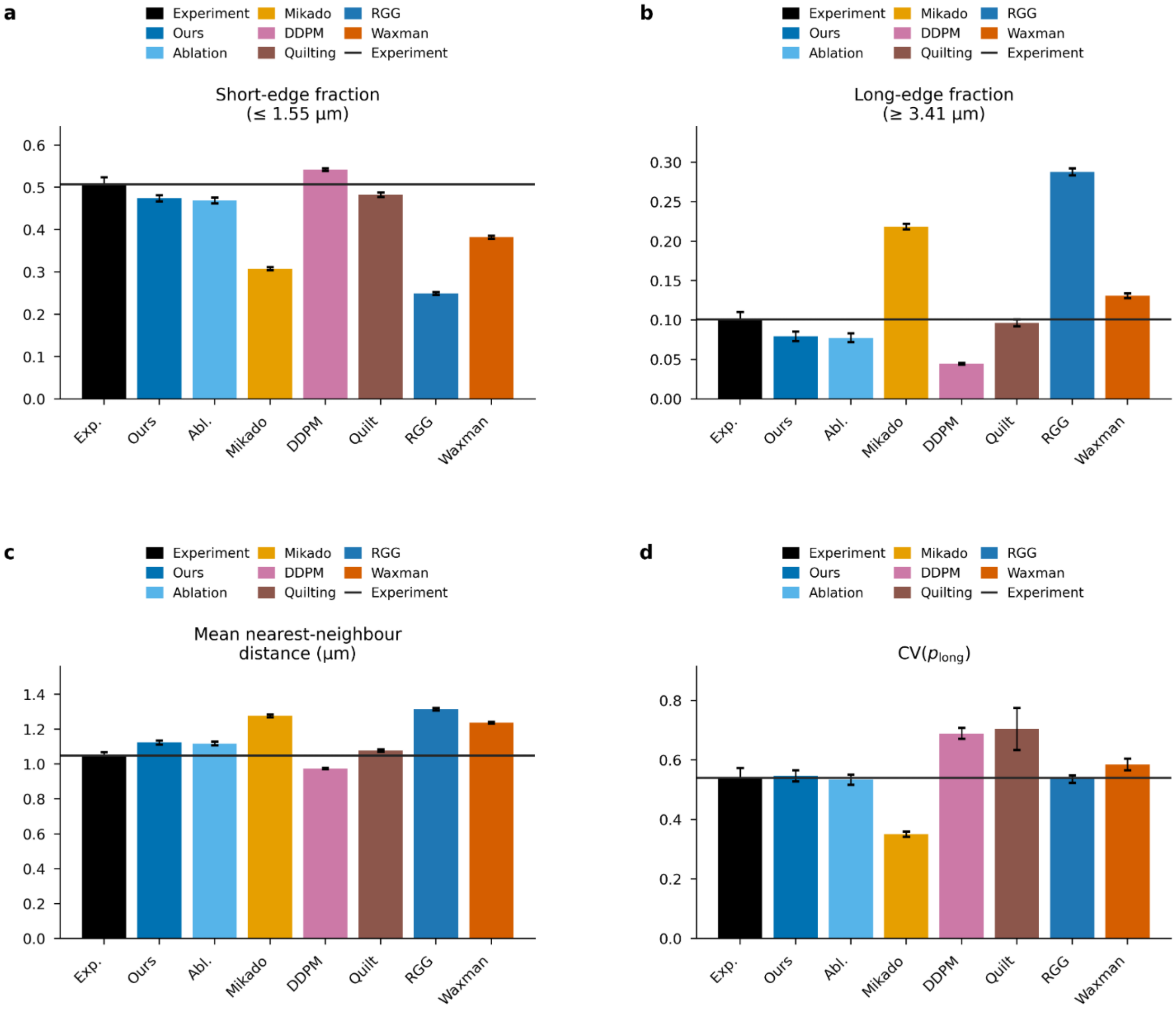

**Figure S15 | Edge classes, node spacing and long-edge variation for all models.** (**a**) Fraction of short edges (≤ 1.55 μm). (**b**) Fraction of long edges (≥ 3.41 μm). (**c**) Mean nearest-neighbor distance. (**d**) Coefficient of variation of $p_{\text{long}}$ within each image. Bars, mean ± s.d. over 20 graphs: one for each held-out image for experiment, generator, ablation and Mikado; five from each of images 71–74 for DDPM, quilting, RGG and Waxman. Horizontal line, experiment. The generator has slightly fewer long edges than the experiment (0.08 versus 0.10). Mikado and RGG have too many long edges and DDPM too few. The generator, the ablation and RGG all match the experimental CV of $p_{\text{long}}$ (about 0.54), Mikado is lower (0.34), and DDPM and quilting are higher (about 0.7), so this measure alone does not show the effect of the spatial field.

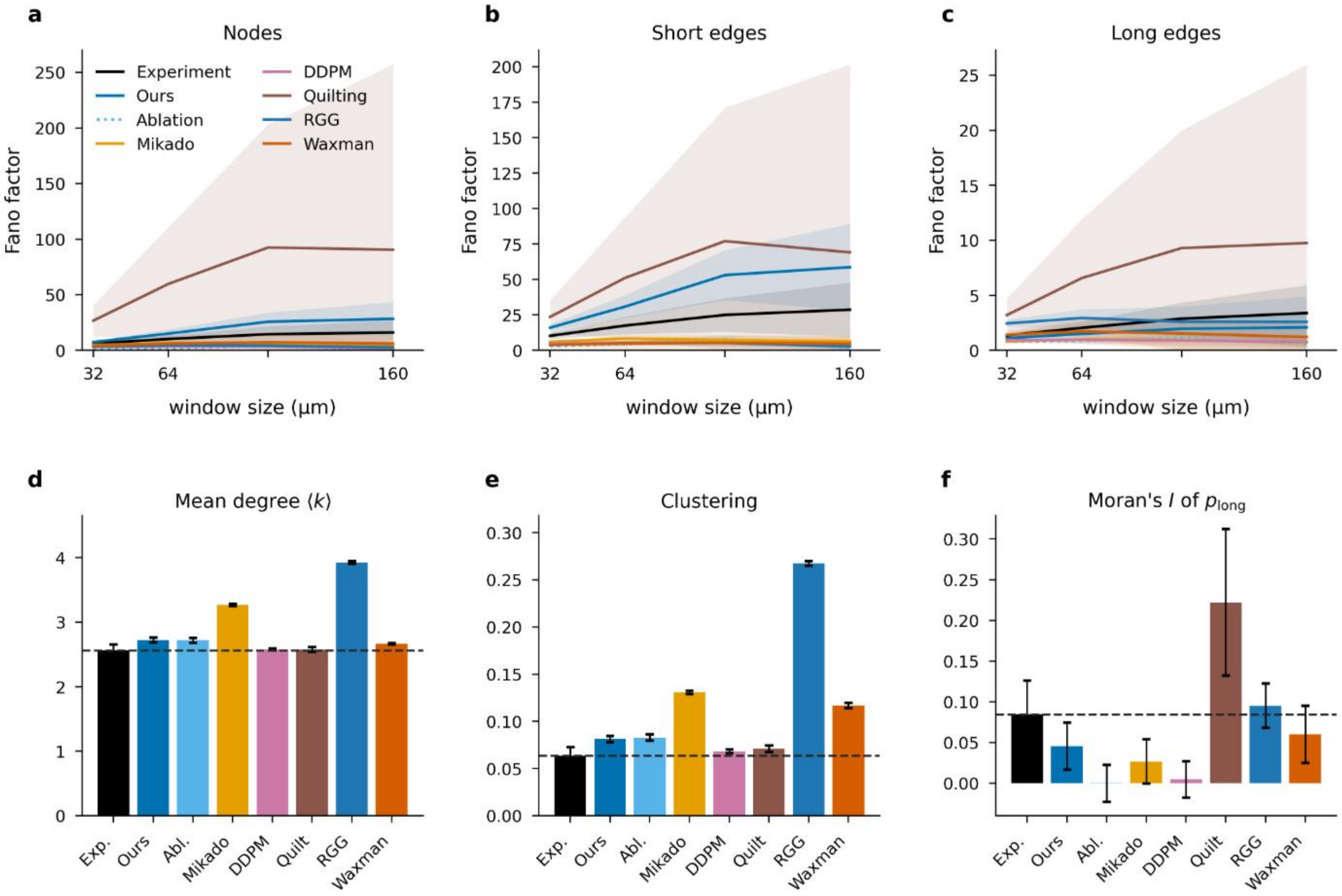

**Figure S16 | Clustering versus window size, and connectivity.** (**a–c**) Fano factor of nodes (**a**), short edges (**b**) and long edges (**c**) versus window size; bands, ± 1 s.d. (**d–f**) Mean degree (**d**), clustering coefficient (**e**) and Moran’s $I$ of $p_{\text{long}}$ (**f**); dashed lines, held-out mean. In the experiment, clustering of nodes and of both edge classes grows with window size. The generator follows this growth for nodes and short edges but overestimates it about twofold at 160 µm; for long edges it falls below the experiment at 160 µm. Quilting overestimates the clustering of nodes and long edges more strongly and varies widely among images, and the ablation, Mikado, DDPM, RGG and Waxman remain well below the experiment for nodes and short edges. In **f**, Moran’s $I$ is about 0.085 for the experiment, 0.045 for the generator, 0.03 for Mikado, 0.22 for quilting and near 0 for the ablation and DDPM. RGG (0.095) and Waxman (0.06) are also close to the experiment.

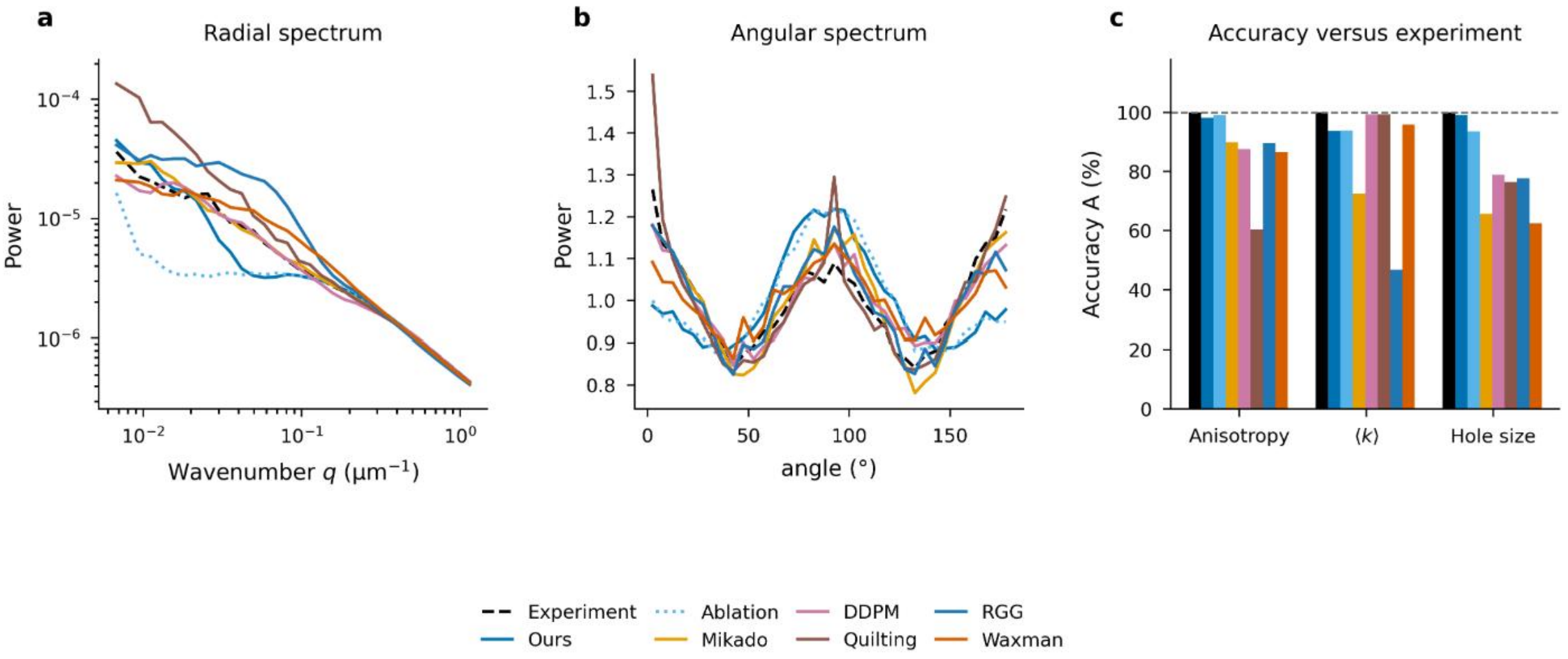

**Fig. S17 | Fourier spectra of the binary images.** (**a**) Radially averaged power spectrum versus wavenumber $q$. At $q \approx 0.04$–$0.07$ μm$^{-1}$ the generator has less than half the experimental power. The ablation lacks power at all wavenumbers below about 0.07 μm$^{-1}$. (**b**) Angular power spectrum. The experiment has its main maximum near 0° and 180° and a weaker one near 90°, whereas the generator and the ablation have their only clear maximum near 90°. The generator does not model wire orientation. (**c**) Accuracy $A$ relative to the held-out mean for spectral anisotropy, mean degree and median hole area. Mean degree: generator 94%, DDPM 99%, Mikado 72%. The anisotropy value measures the strength of the angular variation and not its direction. Mikado has the best spectrum score (1.11, compared with 1.17 for the generator; table S2), so image-level spectra alone do not separate the models.

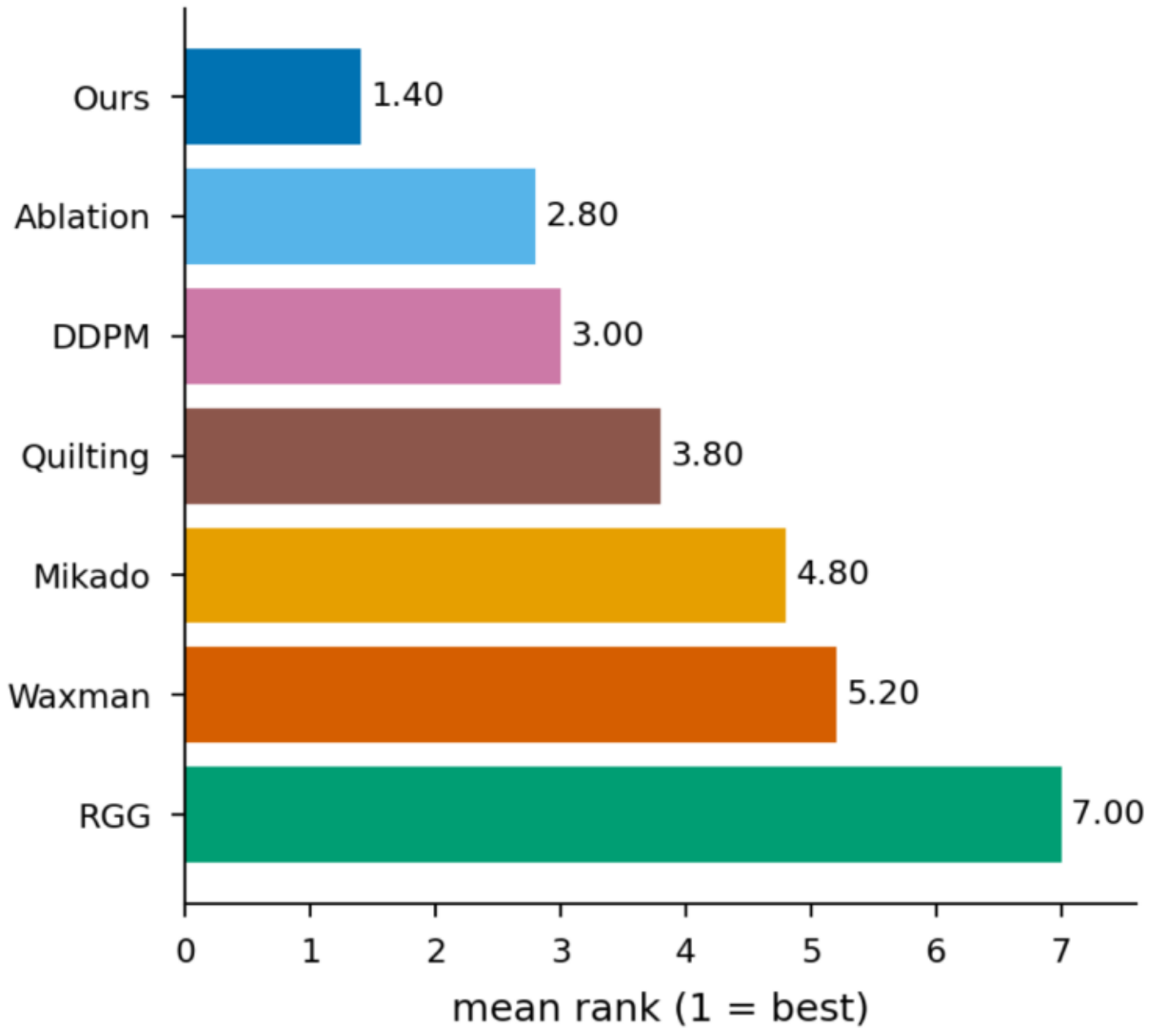

**Figure S18 | Mean rank of all models.** Mean of the ranks in the five groups of table S2, without weighting; 1 is best. Every model has one output for each held-out image. The generator ranks first (1.40), followed by the ablation (2.80), DDPM (3.00), image quilting (3.80), Mikado (4.80), Waxman (5.20) and RGG (7.00).

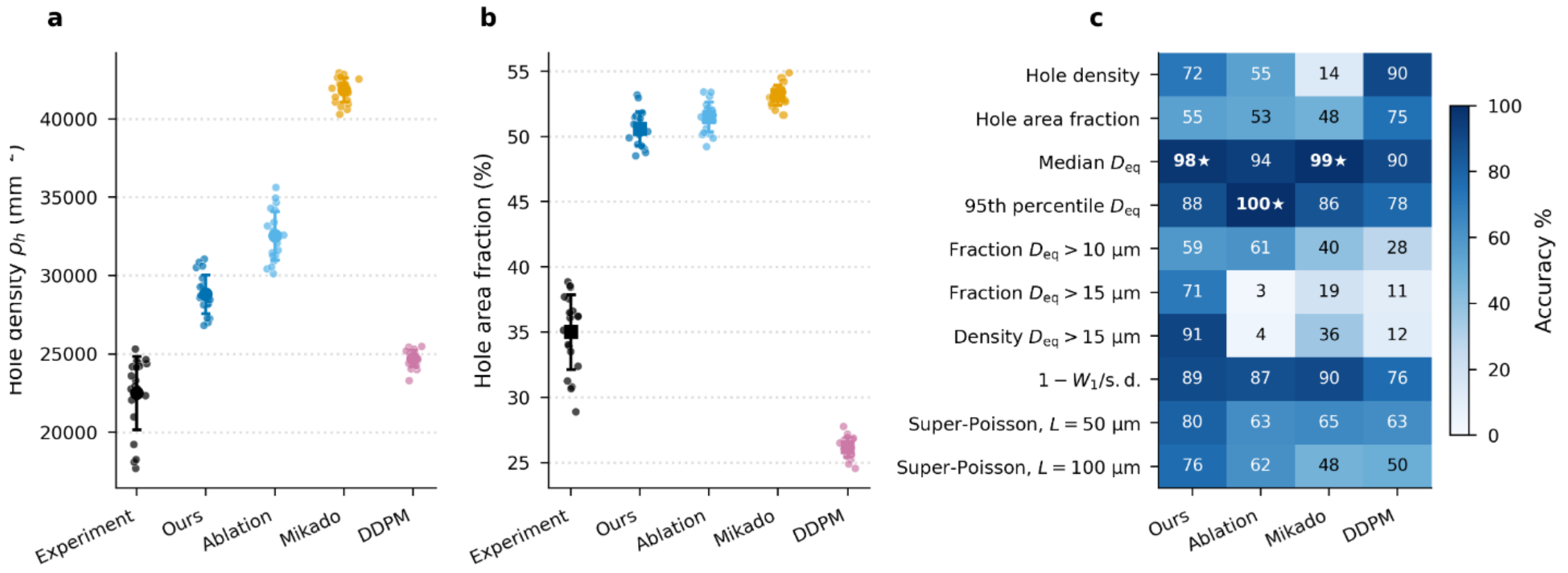

**Figure S19 | Number, area and accuracy of holes.** Wire coverage of all models is matched to the experiment. (**a**) Holes per $mm^2$ (solidity $\geq 0.6$). All models produce more holes than the experiment; DDPM is closest, followed by the generator. (**b**) Fraction of image area in counted holes: about 35% for the experiment, 26% for DDPM and 50–54% for the other models. Points, individual images; markers and bars, mean ± s.d. (**c**) Accuracy $A$ for each hole metric; ★, $A \geq 95\%$. For holes larger than 15 µm, the density accuracy is 91% for the generator, 36% for Mikado, 12% for DDPM and 4% for the ablation. The generator reaches 71% for the fraction of such holes, because it makes more holes in total. Mikado has the best median and Wasserstein score, and the ablation the best 95th percentile.

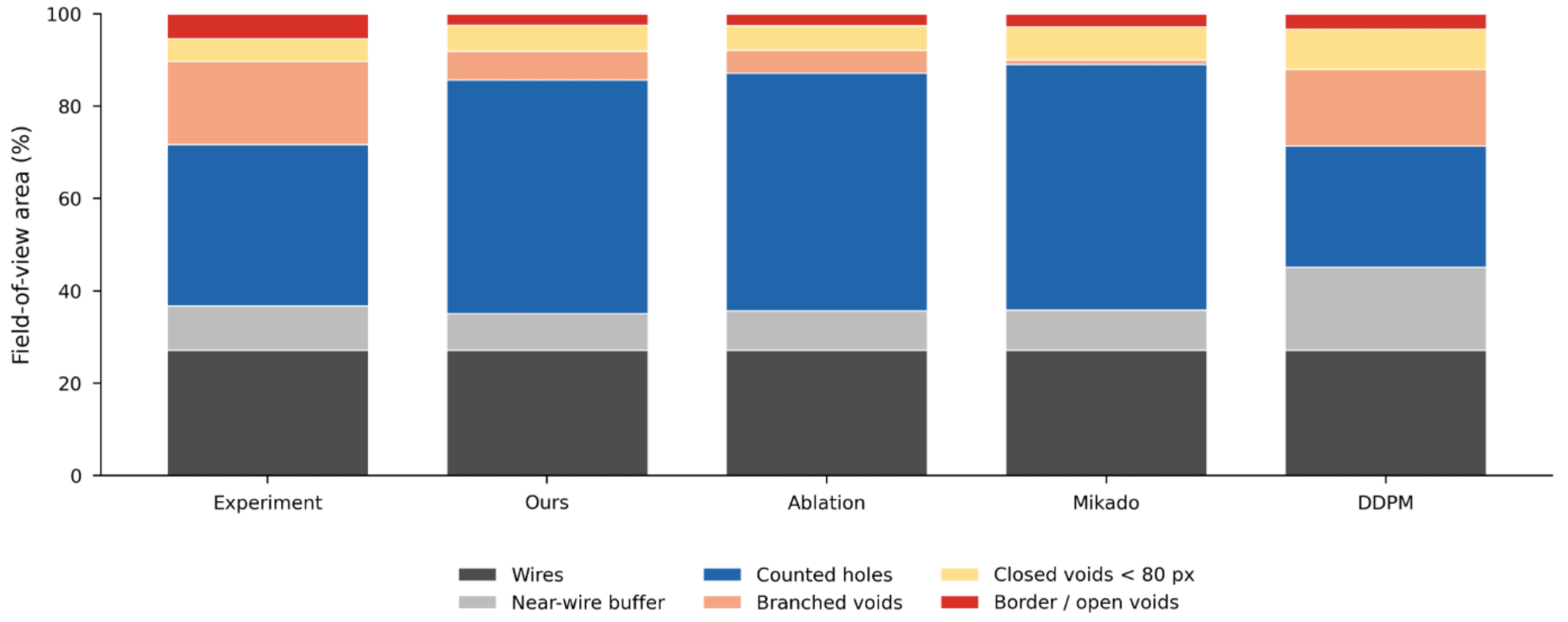

**Figure S20 | Division of image area into wires, holes and other voids.** The six classes add up to 100%: wires (27.2%, matched); a 1 px buffer around wires that is excluded from hole detection (8–10%, but 18% for DDPM); counted holes (closed, $\geq 80$ px, solidity $\geq 0.6$); branched voids (closed, $\geq 80$ px, solidity $< 0.6$); closed voids $< 80$ px; and voids that touch the image border. Branched voids fill about 18% of the experimental images, 17% of the DDPM images and 1–6% of the other model outputs. They are not counted as holes, which explains much of the difference in hole area between the experiment and the generator, ablation and Mikado.

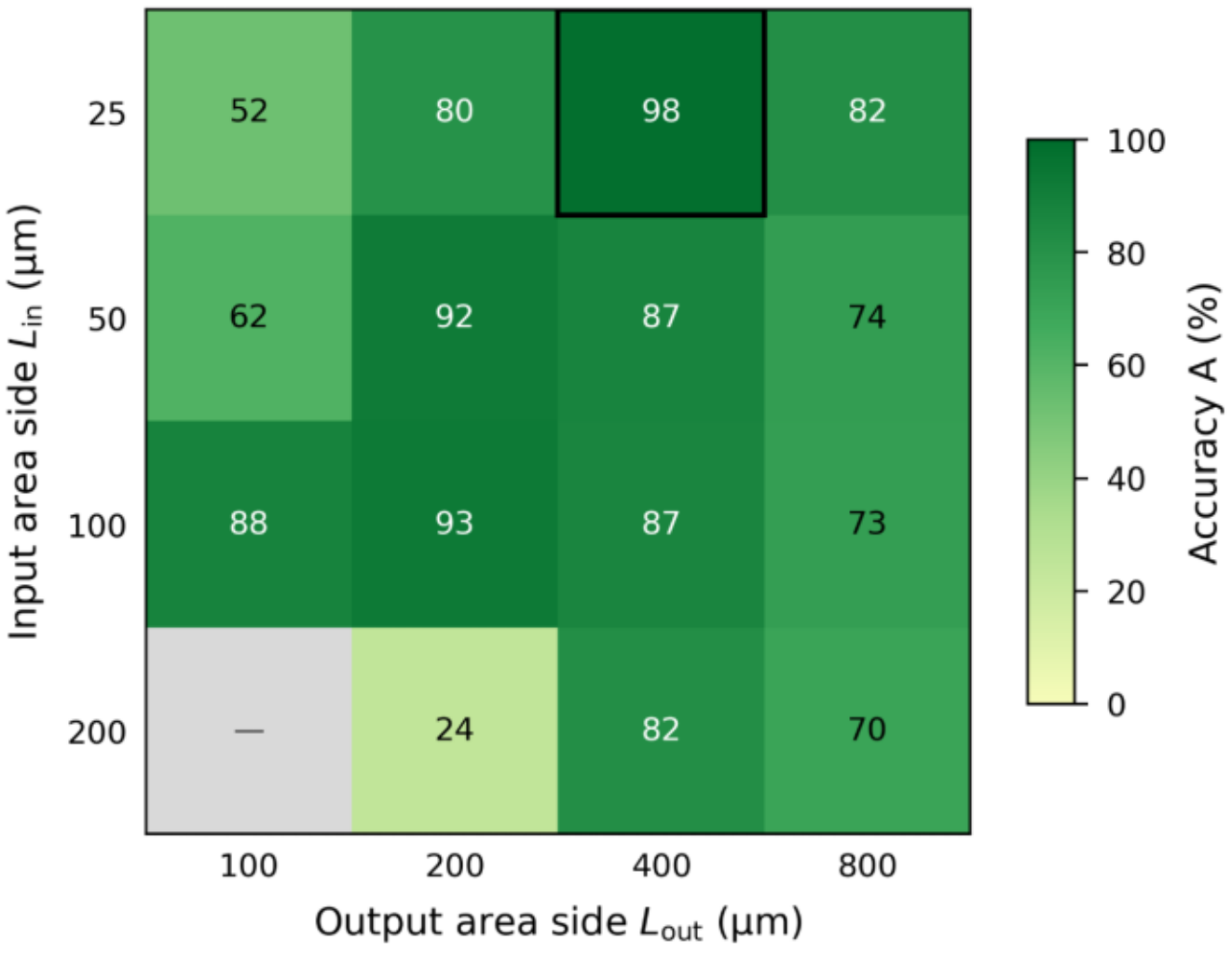

**Figure S21 | Accuracy versus input and output size.** Accuracy $A$ of the node density for input regions of 25–200 µm side (rows) and outputs of 100–800 µm side (columns). Gray, not computed (output smaller than input). $A$ exceeds 95% only for a 25 µm input expanded to 400 µm (boxed). It is 80–98% for outputs of 200–400 µm from inputs of 25–100 µm and 70–82% for 800 µm outputs. For a 200 µm output from a 200 µm input it is 24%, because the extracted density is about 1.8 times that of the experiment.

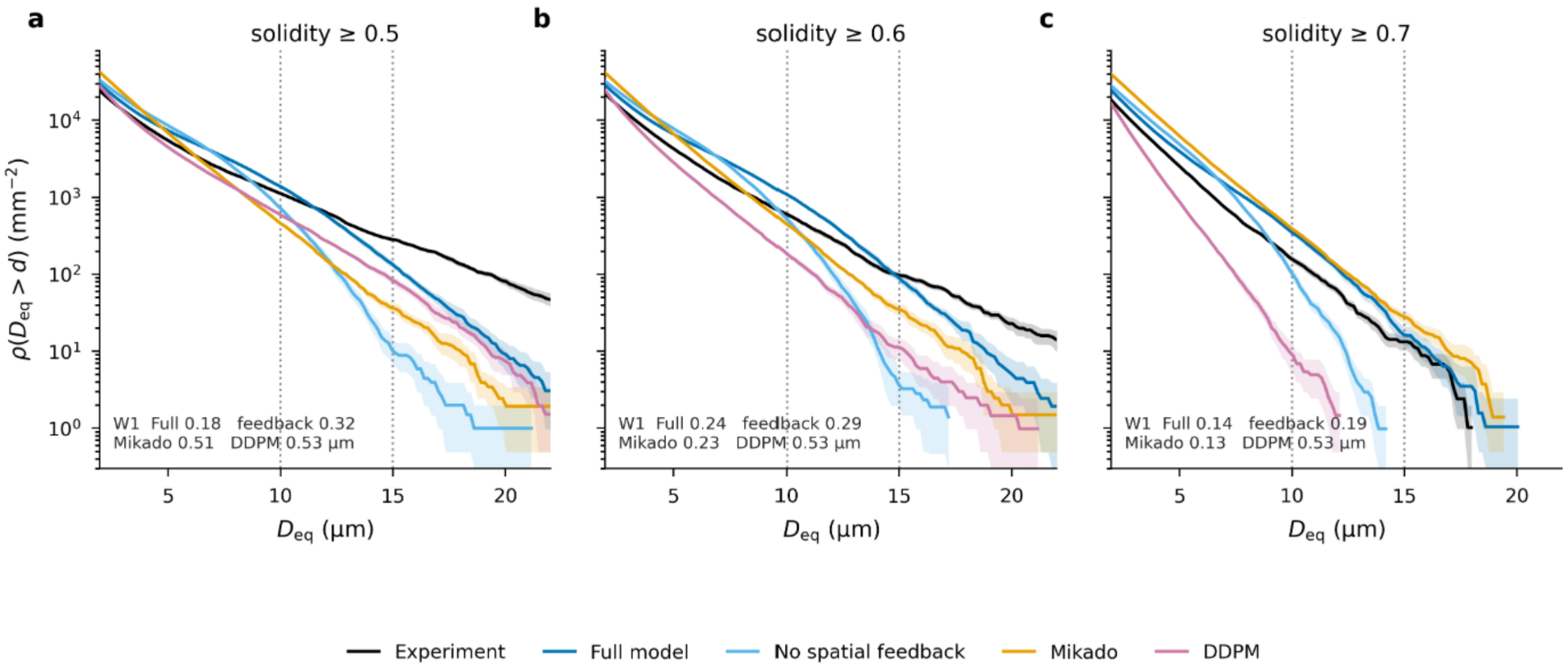

**Figure S22 | Dependence of the large-hole density on the solidity threshold.** $\rho(D_{eq} > d)$ for solidity ≥ 0.5 (**A**), 0.6 (**B**) and 0.7 (**C**). Legends give the Wasserstein-1 distance to experiment (µm). Full model, the generator; No spatial feedback, the ablation. At 0.6 the generator matches the experiment at $d = 15$ µm, but it lies above it at 10 µm and below it for larger holes (about 5 versus 23 per $mm^2$ at 20 µm). At 0.5, which admits branched voids, the generator gives about half the experimental density at 15 µm (about 130 versus 290 per $mm^2$), although it has the smallest $W_1$ (0.18 µm versus 0.32–0.53 µm). At 0.7 most large experimental holes are excluded, and the generator (0.14 µm) and Mikado (0.13 µm) have nearly the same $W_1$. $W_1$ is dominated by the many small holes; at 0.6 it does not separate the generator (0.24 µm) from Mikado (0.23 µm); the ablation has 0.29 µm and DDPM 0.53 µm.

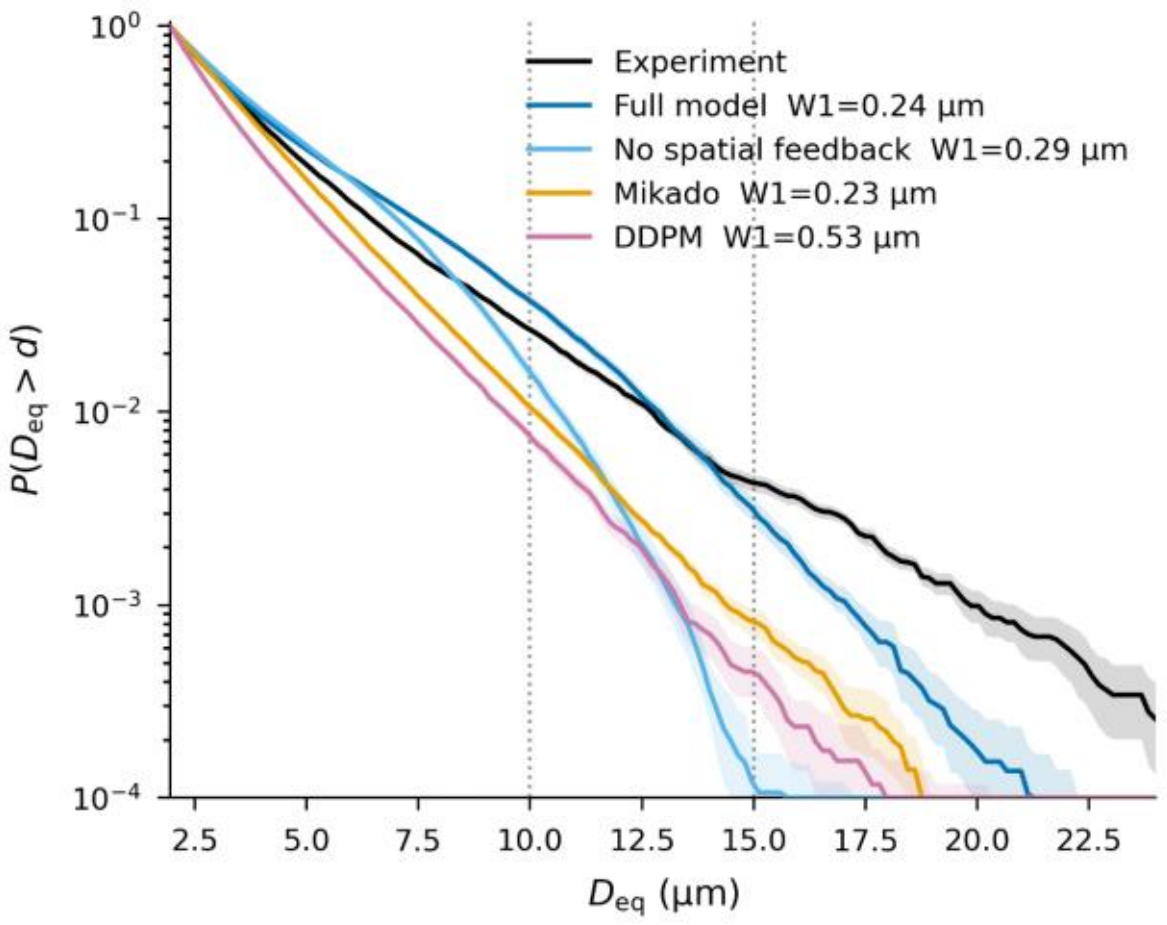

**Figure S23 | Fraction of holes larger than *d*.** $P(D_{eq} > d)$ for the holes of Fig. 3e (solidity $\geq 0.6$). The fraction is normalized by the total number of holes, so a model that produces more small holes shows a lower fraction of large holes even at the same large-hole density.

# Supplementary Tables

**Table S1. Dependence of graph descriptors on network size.** Fits to the mean values of 15 nested windows (Fig. 1, d to f) and to the subset with $s \geq 1$ ($N \geq 338$). $N$, number of nodes; $s$, window area divided by 32 × 32 µm; $R^2$, coefficient of determination.

| Descriptor | All 15 windows | $R^2$ | Windows with $s \geq 1$ | $R^2$ |
| --- | --- | --- | --- | --- |
| Number of nodes | $N = 350.98\ s\ (0.343\ \mu m^{-2})$ | – | – | – |
| Mean degree | $1.929\ N^{0.046}$ | 0.635 | $2.503\ N^{0.013}$ | 0.844 |
| Closeness centrality | $0.938\ N^{-0.431}$ | 0.910 | $0.517\ N^{-0.360}$ | 0.982 |
| Assortativity | $-0.0476 + 2.46 \times 10^{-6}\ N$ | 0.038 | linear | 0.224 |

Mean degree changes by only about 6% between $s = 1$ and $s = 100$, and assortativity does not depend systematically on $N$; neither is a strong scaling law.

**Table S2. Group scores and ranks of all models.** Groups are defined in Supplementary Note 4. (**A**) Scores against the held-out images 71–90; lower is better, and a score near 1 equals the difference between the calibration and held-out images. The Experiment row compares the 70 calibration images with the held-out images. Every model has one output for each held-out image ($n = 20$). Bold, best model.

| A Score | Local | Scaling | Spatial | Spectrum | Voids |
| --- | --- | --- | --- | --- | --- |
| Experiment | 1.08 | 1.00 | 0.94 | 0.88 | 1.03 |
| Generator (Ours) | 1.44 | **1.04** | **1.92** | 1.17 | **1.05** |
| Ablation | 1.53 | 1.25 | 2.00 | 2.08 | 1.64 |
| DDPM | 2.58 | 1.08 | 2.33 | 1.53 | 2.36 |
| Image quilting | **1.23** | 1.74 | 2.36 | 3.68 | 2.44 |
| Mikado | 6.89 | 5.77 | 6.19 | **1.11** | 3.25 |
| Waxman | 3.03 | 2.61 | 3.88 | 3.36 | 3.36 |
| RGG | 11.02 | 11.37 | 8.16 | 5.50 | 4.38 |

(**B**) Rank of each model within each group and mean rank.

| B Rank | Local | Scaling | Spatial | Spectrum | Voids | Mean |
| --- | --- | --- | --- | --- | --- | --- |
| Generator (Ours) | 2 | 1 | 1 | 2 | 1 | 1.40 |
| Ablation | 3 | 3 | 2 | 4 | 2 | 2.80 |
| DDPM | 4 | 2 | 3 | 3 | 3 | 3.00 |
| Image quilting | 1 | 4 | 4 | 6 | 4 | 3.80 |
| Mikado | 6 | 6 | 6 | 1 | 5 | 4.80 |
| Waxman | 5 | 5 | 5 | 5 | 6 | 5.20 |
| RGG | 7 | 7 | 7 | 7 | 7 | 7.00 |

**Table S3. Main model parameters.** Lengths in pixels are converted with 0.194 µm per pixel.

| Model | Parameter | Value |
| --- | --- | --- |
| Generator | Node-number factor $\lambda_N$ | 1.50 |
| | Log-density fields | (0.265, 7.7 µm) and (0.12, 100 µm) |
| | Conditioning on the input density | 0.40, correlation length 45 µm |
| | Density grid / $z$ grid | 256 × 256 / 128 × 128 |
| | Lattice for node placement | 12 × 8.6 units (0.23 × 0.17 µm) |
| | $\rho$ | −0.90 |
| | Correlation length of $\xi_z$ | 6.0 µm |
| | Base long-edge probability | 0.10 |
| | Weights: angle, radial, orientation, spatial | 1.0, 1.25, 0, −0.8 |
| | Neighbors stored / used in the Markov chain | 100 / 40 |
| | Markov-chain sweeps | 400 |
| | Changed in the ablation | log-density amplitudes, spatial weight and $\rho$ set to 0 |
| | Longest Delaunay initial edge | 800 units (15.5 µm) |
| | Clearance from other nodes | 8 units (0.16 µm) |
| | Short / long thresholds | 1.55 µm / 3.41 µm |
| Mikado | Wire length | 30 µm |
| | Persistence length | 20 µm |
| | Wires per area | 0.0289 $µm^{-2}$ |
| RGG | Node density / cut-off | 0.0716 $µm^{-2}$ / 7.0 µm |
| DDPM | Training patch | 256 px (49.6 µm) |
| | Sampling window | 64 px (12.4 µm) |
| | Batch size, learning rate, EMA decay | 4, $10^{-4}$, 0.9999 |
| | Diffusion steps, schedule | 1,000, squared cosine |
| | Training steps | 36,000 |
| | Sampling | 20 DDIM steps with RePaint resampling |
| Image quilting | Patch / overlap | 156 px / 26 px (30.2 µm / 5.0 µm) |
| | Candidates per patch | 5,000 |
| All models | Line width of rendered images | 1.2 px (0.23 µm) |